\documentclass[floats,twocolumn,prx]{revtex4-2}
\usepackage{eurosym}
\usepackage{graphics}
\usepackage[thmmarks]{ntheorem}
\usepackage{graphicx}
\usepackage{adjustbox}
\usepackage{algorithm}
\makeatletter
\def\ftype@algorithm{8}
\expandafter\newbox\csname fbox@8\endcsname
\makeatother
\usepackage{algpseudocode}
\usepackage{amsmath}
\usepackage{amsfonts}
\usepackage{amssymb}
\usepackage{float}
\usepackage{longtable}
\usepackage{flushend}
\usepackage{epsfig}
\usepackage{latexsym}
\usepackage{bbm}
\usepackage{bm}
\usepackage{psfrag}
\usepackage[utf8]{inputenc}
\usepackage[T1]{fontenc}
\usepackage{physics}%
\usepackage{color}
\usepackage{multirow}
\usepackage{mathtools}
\usepackage{soul}
\usepackage{hyperref}
\usepackage{mathrsfs}
\usepackage[mathscr]{eucal}
\usepackage[normalem]{ulem}
\usepackage[makeroom]{cancel}
\usepackage{braket}

\DeclareMathOperator*{\argmax}{arg\,max}

\begin{document}

\title{Benchmarking Entanglement Swapping Strategies in Repeater Chains}
\author{Matthew Barber}
\author{Stefano Pirandola}
\affiliation{Department of Computer Science, University of York, York YO10 5GH, United Kingdom}

\begin{abstract}

Entanglement swapping is the main means by which quantum networks distribute entanglement over long distances.
In practice, swaps do not always succeed, so the order in which a repeater chain performs them can greatly affect the rate at which it distributes end-to-end entanglement.
We compare the performance of several established swapping strategies on random heterogeneous repeater chains.
These include the optimal deterministic strategy, which uses a single fixed swapping tree; the optimal stochastic strategy, which chooses a tree at random for each entangled pair (ebit) it delivers; and several heuristic deterministic strategies.
We give FastOpt, a quadratic-time algorithm for finding the optimal deterministic strategy on chains with arbitrary link rates and swap success probabilities.
We compare the strategies with two metrics: their end-to-end rates and how long they make ebits queue in memory.
Although the optimal stochastic strategy achieves the highest end-to-end rate by definition, it makes ebits wait in memory for long periods.
When we model decoherence in currently available quantum memories, the optimal deterministic strategy distributes more end-to-end distillable entanglement per unit time than the optimal stochastic strategy, averaged over random chains, beyond a crossover chain length.
This length grows with the quality of the memory, from about $2$ repeaters for quantum dots to about $23$ for neutral atoms.

\end{abstract}

\maketitle

\section{Introduction}

\begin{figure*}
    \centering
    \includegraphics[width=0.75\textwidth]{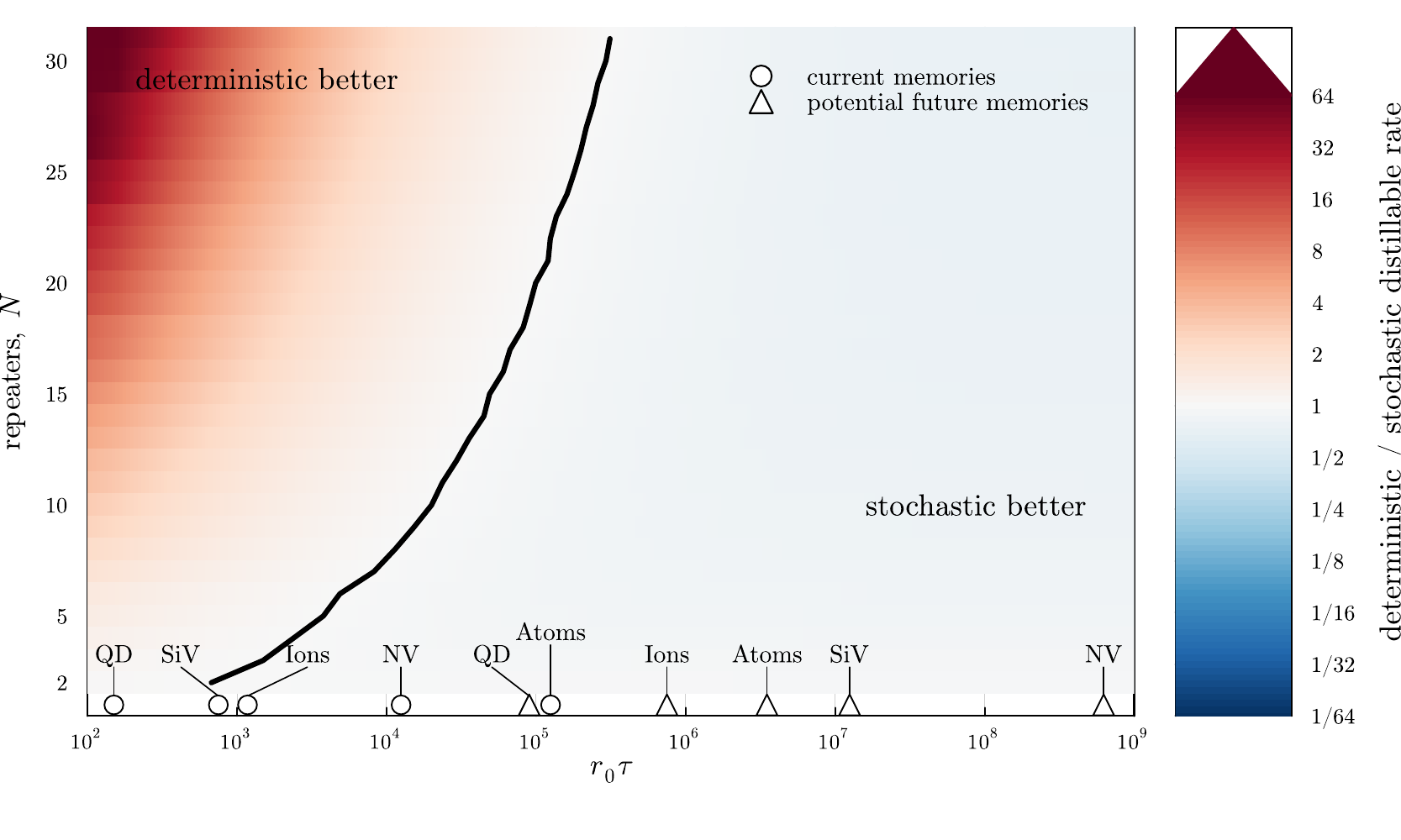}
    \vspace{-0.5cm}
    \caption{Which of the two optimal strategies delivers distillable entanglement faster depends on the length of the chain and the quality of the memories. The colour shows the ratio of the rate at which the optimal deterministic strategy delivers distillable entanglement to the rate at which the optimal stochastic strategy does, as a function of the number of repeaters $N$ and the memory figure of merit $r_{0}\tau$, for $x_{0} = 10\text{km}$ and $p_{1} = \dots = p_{N} = \frac{1}{2}$. In red regions the optimal deterministic strategy is faster, and in blue regions the optimal stochastic strategy is faster. The colour scale is logarithmic and symmetric about $1$, and ratios above $64$ are shown as $64$. Circles and triangles mark the current and possible future values of $r_{0}\tau$ for the platforms of Table~\ref{tab:Memories}. For each $N$, we generated $1{,}000$ random chains and estimated $r_{AB}\mathbb{E}\left(D\left(E_{\left\{A, B\right\}}\right)\right)$ for both strategies on each chain by simulation (Appendix~\ref{AgeSampling}). Each value shown is the ratio of the two strategies' means over these chains, lightly smoothed along $r_{0}\tau$. The black line marks where the smoothed ratio is $1$. We omit $N = 1$, where both strategies perform the same single swap.}
    \label{fig:Hook}
\end{figure*}

Quantum information theory has resources with no classical counterpart.
One of the most important is bipartite entanglement, which underpins many quantum information protocols \cite{QuantumTeleportation, SuperDenseCoding, BB84, Ekert1991, pirandola2020advances}.
This raises the question of how best to distribute entanglement between two distant parties.
\par
Entanglement can be created only locally, so the most direct way of distributing entanglement between two parties is to create an entangled pair of systems and send one half to each party.
Unfortunately, a fundamental rate--loss trade-off limits how far we can send the halves before the entanglement is lost \cite{Pirandola_2017}.
\par
The solution is to place the two parties in a quantum network: a set of nodes joined by communication lines.
Instead of distributing entanglement over one long line, we can find a path of shorter lines between the two parties and distribute entanglement along each line in turn.
Some of the transmitted systems are still lost but, because the lines are short, many survive.
The surviving entanglement is also degraded by its interaction with the environment.
However, the intermediate nodes, called repeaters, can remove these imperfections by entanglement distillation or quantum error correction, at the cost of some of the transmitted systems \cite{Muralidharan_2016}.
\par
\begin{figure}[h]
    \centering
    \includegraphics[width=0.48\textwidth]{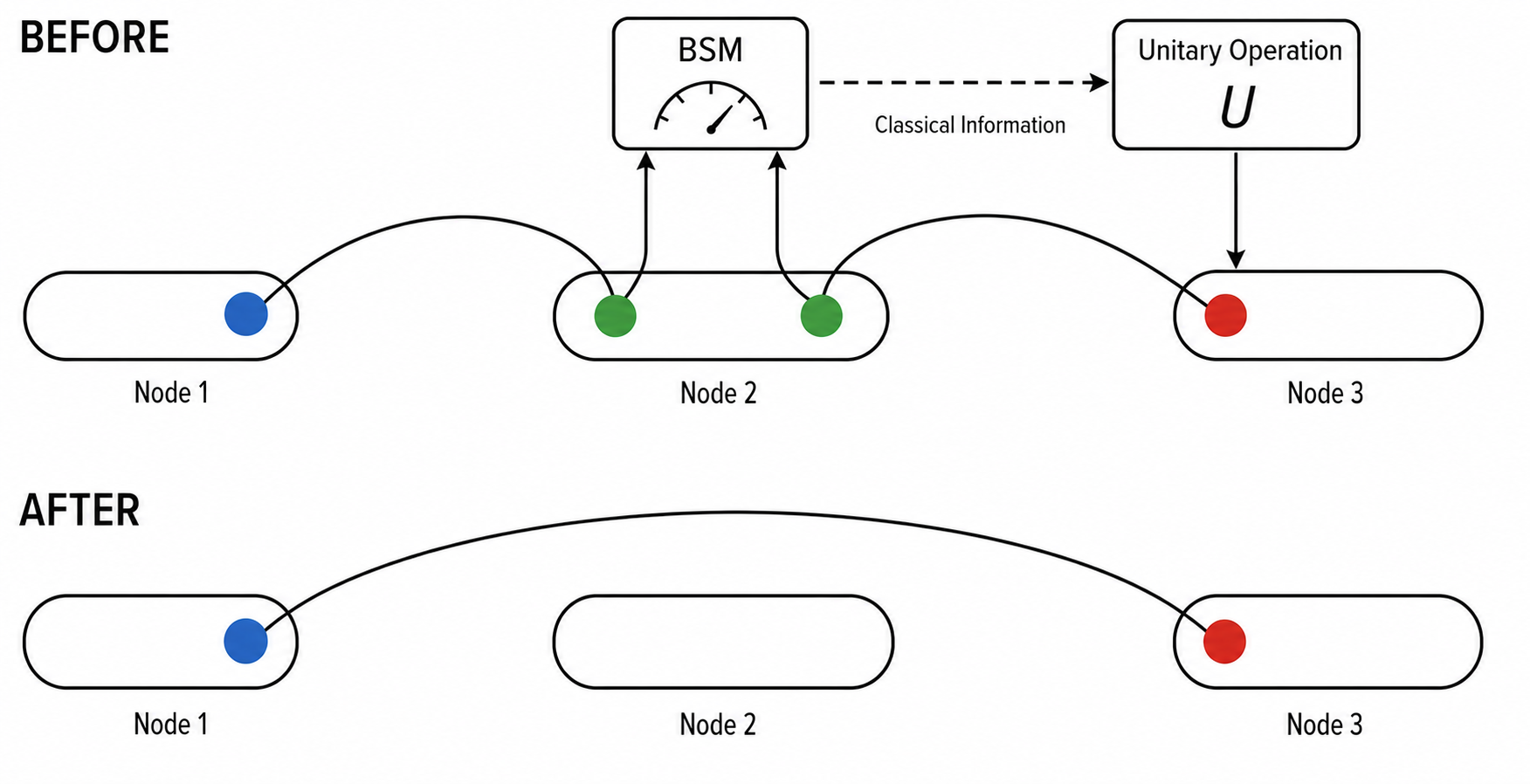}\\[2pt]
    \includegraphics[width=0.48\textwidth]{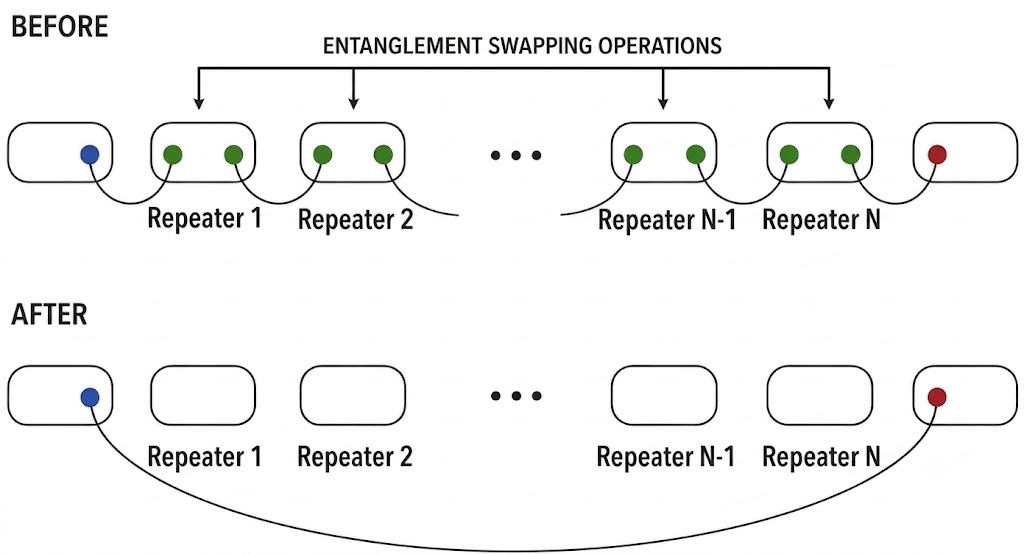}
    \caption{Entanglement swapping. Circles denote qubits and curves denote entanglement. (a) A basic swap. Node 2 performs a Bell-state measurement (BSM) on its two qubits and sends the result to node 3. To obtain a particular Bell state, node 3 then applies a unitary correction to its qubit that depends on the result. Through local operations and classical communication, the ebits linking nodes 1 and 2 and nodes 2 and 3 thus become a single ebit linking nodes 1 and 3. In effect, node 2 teleports its half of the first ebit to node 3. (b) Swapping along a repeater chain with $N$ intermediate repeaters. $N$ swaps convert $N+1$ ebits linking neighbouring nodes into a single ebit shared by the two end nodes.}
    \label{fig:Swapping}
\end{figure}

Suppose the network has three users -- Alice, Bob and Charlie -- and that Alice and Bob each share a maximally entangled qubit pair, or ebit, with Charlie.
The three users can then convert these two ebits into a single ebit shared by Alice and Bob, using only local operations and classical communication.
This process, called entanglement swapping \cite{PhysRevLett.71.4287}, is depicted in Figure~\ref{fig:Swapping}(a).
If Alice and Bob are instead connected through several repeaters and each pair of neighbouring nodes shares an ebit, a successful swap at every repeater leaves Alice and Bob sharing an ebit (Figure~\ref{fig:Swapping}(b)).

\par
In practice, swaps do not always succeed, because it is hard to tell Bell states apart.
With standard passive linear optics, for example, a swap succeeds with probability at most $\frac{1}{2}$ \cite{Calsamiglia_2001}.
If a swap fails, both ebits are lost and nothing is produced.
Because failed swaps destroy valuable entanglement, the order of swaps along the chain affects the rate at which it distributes end-to-end entanglement (the end-to-end rate) \cite{OptimalStochastic}.
\par
Researchers have made considerable progress in finding good swapping strategies.
Broadly, these techniques aim either to produce end-to-end entanglement on demand or to produce it continuously.
For on-demand production, the usual aim is to minimize the expected time to produce a given number of ebits from scratch \cite{Shchukin_2022, Ghaderibaneh_2022, I_esta_2023}.
For continuous production, the usual aim is to maximize the long-run end-to-end rate.
\par
Under idealized assumptions, Dai et al.~\cite{OptimalStochastic} show how to find the optimal strategy for continuous entanglement distribution.
In general, it is not a fixed swapping tree but a stochastic strategy, in which each end-to-end ebit comes from a random sequence of swaps.
As we shall show, this strategy faces two serious practical obstacles.
First, finding it with the framework of Dai et al.~\cite{OptimalStochastic} quickly becomes computationally expensive as chains grow longer.
A rough estimate suggests that, with standard interior-point solvers, the time needed may grow somewhere between order $N^{\frac{15}{2}}$ and order $N^{\frac{21}{2}}$, where $N$ is the number of intermediate repeaters in the chain.
(Throughout, we give computational complexities as $N \to \infty$.)
Second, it makes ebits queue in quantum memory for long periods, which badly degrades them.
\par
Under the same assumptions, dynamic programming over the segments of the chain finds the optimal deterministic strategy: the single best fixed swapping tree.
Cen et al.~\cite{2025ITNet..33..146C} call the basic implementation of this approach Pure-DP (see also Refs.~\cite{Jiang_2007, Goodenough_2021}); it takes $N^{3}$ time.
We present FastOpt, an implementation that takes $N^{2}$ time and finds the same tree for arbitrary link rates and swap success probabilities.
Two special cases are equivalent to problems that have already been studied.
When every swap succeeds with the same probability, finding the optimal tree is equivalent to building an alphabetic minimax tree, which takes $N\log\left(N\right)$ time~\cite{HuKleitmanTamaki_1979, KirkpatrickKlawe_1985} or, under assumptions on how the input is represented, linear time~\cite{Gawrychowski_2013}.
When every link has the same rate, it is equivalent to searching a path with weighted queries, for which Cicalese et al.~\cite{Cicalese_2012} give a quadratic-time algorithm.
Neither algorithm applies directly when both the link rates and the swap success probabilities vary.
\par
Cen et al.~\cite{2025ITNet..33..146C} propose a heuristic algorithm, which runs in $N\left(\log\left(N\right)\right)^{3}$ time, for choosing a deterministic swapping tree for continuous entanglement distribution.
Mai et al.~\cite{mai2025optimalordersentanglementswapping} give another heuristic algorithm, which we show can be performed in $N\log\left(N\right)$ time.
Neither, however, is guaranteed to find an optimal tree.
\par
Section~\ref{Preliminaries} introduces concepts for describing deterministic swapping strategies.
We discuss how the order in which repeaters perform swaps affects the end-to-end rate, and develop notation to describe any swapping order.
\par
Section~\ref{Optimal} presents deterministic swapping strategies from the literature, including the heuristic strategies of Cen et al.~\cite{2025ITNet..33..146C} and Mai et al.~\cite{mai2025optimalordersentanglementswapping}.
It also presents FastOpt, our $\Theta\left(N^{2}\right)$-time algorithm for finding the optimal deterministic strategy, and compares its running time with that of finding the optimal stochastic strategy.
\par
Section~\ref{Comparison} compares the end-to-end rates of the deterministic strategies from Section~\ref{Optimal} and the optimal stochastic strategy of Dai et al.~\cite{OptimalStochastic} on randomly generated heterogeneous chains.
We show that the optimal deterministic strategy achieves a large fraction of the end-to-end rate of the optimal stochastic strategy, especially on highly heterogeneous chains.
We also show that the heuristic strategies of Section~\ref{Optimal} perform similarly to the optimal deterministic strategy under some conditions but not others.
Typically, the FastHED strategy of Cen et al.~\cite{2025ITNet..33..146C} comes close to the optimal deterministic rate on relatively homogeneous chains, whereas the VoraSwap strategy of Mai et al.~\cite{mai2025optimalordersentanglementswapping} performs similarly to the optimal deterministic strategy when link rates are very heterogeneous.
\par
Finally, Section~\ref{Queueing} considers queueing: before a swap, the first of its two ebits must wait in memory until the second arrives.
Real quantum memories are imperfect, so queueing ebits gradually become noisier.
We show that the optimal stochastic strategy of Dai et al.~\cite{OptimalStochastic} makes ebits queue for far longer than the deterministic strategies considered.
We then compare these queueing times with the coherence times of realistic quantum memories to quantify the resulting loss of entanglement quality, and find the chain length beyond which the optimal deterministic strategy delivers distillable entanglement faster (Figure~\ref{fig:Hook}).
\par
Like Dai et al.~\cite{OptimalStochastic}, we make four simplifying assumptions throughout.
First, the links generate entanglement independently of one another.
Second, all operations are perfect.
Third, swaps are fast enough not to limit the end-to-end rate.
Fourth, every node has a perfect quantum memory of unlimited capacity, except in Section~\ref{Queueing}, where we consider imperfect memories.

\section{Preliminaries}\label{Preliminaries}

\subsection{The repeater chain model}

Consider a chain of $N$ repeaters between two endpoints, for some $N \in \left\{0, 1, 2, \dots \right\}$.
That is, a chain $A-R_{1}- \ldots - R_{N}-B$ connects the two parties, $A$ (Alice) and $B$ (Bob), through $N$ intermediate repeaters, $R_{1}, R_{2}, \dots, R_{N}$, and $N+1$ channels.
Neighbouring nodes share entanglement through the channel between them.
We call the direction from $A$ to $B$ `right' and the direction from $B$ to $A$ `left'.
For any two nodes $X$ and $Y$, we call a (possibly noisy) ebit shared between $X$ and $Y$ an $X\text{--}Y$ ebit.
\par
\begin{figure}[h]
    \centering
    \vspace{-0.5cm} 
    \includegraphics[width=0.48\textwidth]{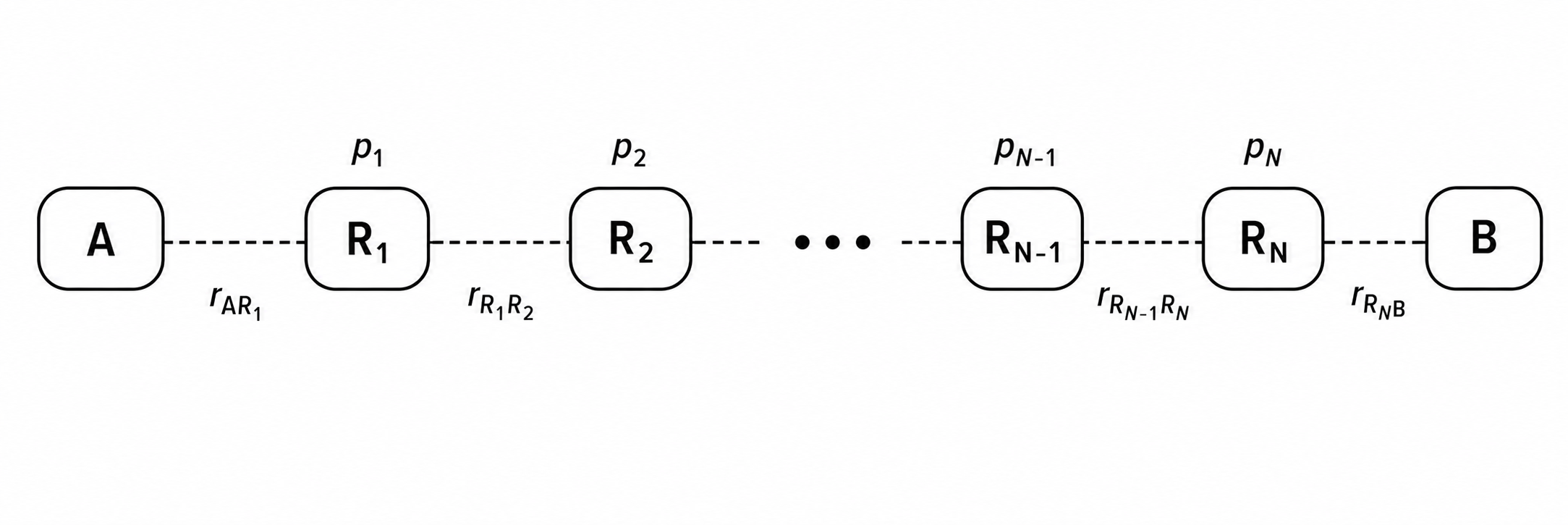}
    \vspace{-1.5cm}
    \caption{The repeater chain model. Dashed lines represent the quantum channels between nodes. The labels below these lines denote the average rate at which neighbouring nodes generate shared ebits. Each label above a repeater represents the probability of an attempted swap succeeding there.}
    \label{fig:RepeaterChain}
\end{figure}

For neighbouring nodes $X$ and $Y$, let $r_{XY}$ be the average rate at which their shared link generates ebits.
We do not assume any particular distribution for the number of ebits the link generates; we assume only that, over a sufficiently long period of length $T$ (perhaps when $T \gg \frac{1}{r_{XY}}$), this number can safely be approximated by $Tr_{XY}$.
For each $n \in \left\{1, 2, \dots, N\right\}$, let $p_{n}$ be the swap success probability at $R_{n}$.
Figure~\ref{fig:RepeaterChain} depicts this model.
To distribute entanglement from one end to the other, a swap must succeed at each repeater.

\subsection{Simultaneous swapping}\label{Simultaneous}

The simplest, and usually least efficient, way to produce end-to-end entanglement is to wait until every pair of neighbouring nodes shares an ebit and then attempt a swap at every repeater at once.
If every swap succeeds, $A$ and $B$ will share an ebit.
However, if even one fails, every ebit involved will be lost.
\par
For every pair of neighbouring nodes $X$ and $Y$, let $M_{XY}^{\text{sim}}$ be the number of $X\text{--}Y$ ebits generated over a period of length $T$.
The repeaters can then attempt $\min\left(\left\{M_{AR_{1}}^{\text{sim}}, M_{R_{1}R_{2}}^{\text{sim}}, \dots, M_{R_{N}B}^{\text{sim}}\right\}\right)$ simultaneous swaps, so the total number of end-to-end ebits produced is
\begin{equation}
    M_{AB}^{\text{sim}} \sim \mathrm{B}\left(\min\left(\left\{M_{AR_{1}}^{\text{sim}}, \dots, M_{R_{N}B}^{\text{sim}}\right\}\right), \prod_{i=1}^{N}p_{i}\right)\text{,}
\end{equation}
where $\mathrm{B}$ denotes a binomial distribution.
We then have
\begin{equation}
    \mathbb{E}\left(M_{AB}^{\text{sim}}\right) = \mathbb{E}\left(\min\left(\left\{M_{AR_{1}}^{\text{sim}}, \dots, M_{R_{N}B}^{\text{sim}}\right\}\right)\right)\prod_{i=1}^{N}p_{i}\text{.}
\end{equation}
Over long periods, the slowest link almost certainly limits the number of swaps, so the long-run end-to-end rate is
\begin{equation}
    r_{AB}^{\text{sim}} = \min\left(\left\{r_{AR_{1}}, r_{R_{1}R_{2}}, \dots, r_{R_{N}B}\right\}\right)\prod_{i=1}^{N}p_{i}\text{.}\label{SimultaneousRate}
\end{equation}

\subsection{Successive swapping}\label{SuccessiveSwapping}

\subsubsection{Strategy description}

Simultaneous swapping is usually highly wasteful.
We now consider strategies in which some swaps must succeed before others are attempted, which we call `successive'.
These strategies always achieve at least as high an end-to-end rate as simultaneous swapping.
When we swap successively, a failed swap does not waste the ebits intended for later swaps, whereas simultaneous swapping spends those ebits on swaps that can no longer succeed.
\par 
The final swap that produces each $A\text{--}B$ ebit takes place at a chosen repeater, $R_{k_{AB}}$.
Whenever $R_{k_{AB}}$ shares an ebit with $A$ and an ebit with $B$, it attempts to swap them.
If there are repeaters between $A$ and $R_{k_{AB}}$, we must also choose the repeater, $R_{k_{AR_{k_{AB}}}}$, at which to perform the final swap to produce an $A\text{--}R_{k_{AB}}$ ebit; likewise for any repeaters between $R_{k_{AB}}$ and $B$.
We continue recursively until every swap is specified.
\par
To describe successive strategies, we order the nodes.
Let $V = \left\{A, R_{1}, R_{2}, \dots, R_{N}, B\right\}$, with $m\left(A\right) = 0$, $m\left(R_{n}\right) = n$ for every $n \in \left\{1, \dots, N\right\}$ and $m\left(B\right) = N+1$.
For every $\left(X, Y\right) \in V^{2}$, we write $X < Y$ if and only if $m\left(X\right) < m\left(Y\right)$.
A successive swapping strategy then assigns each $n \in \left\{1, 2, \dots, N\right\}$ to a unique $\left(X, Y\right) \in V^{2}$ with $X < Y$ and $k_{XY} = n$.
It follows that $X < R_{n} < Y$ and that, whenever an $X\text{--}R_{n}$ ebit and an $R_{n}\text{--}Y$ ebit are both available, $R_{n}$ attempts to swap them to produce an $X\text{--}Y$ ebit.
\par
\begin{figure*}
    \centering

    \begin{minipage}[b]{0.48\textwidth}
        \centering
        \includegraphics[width=\linewidth]{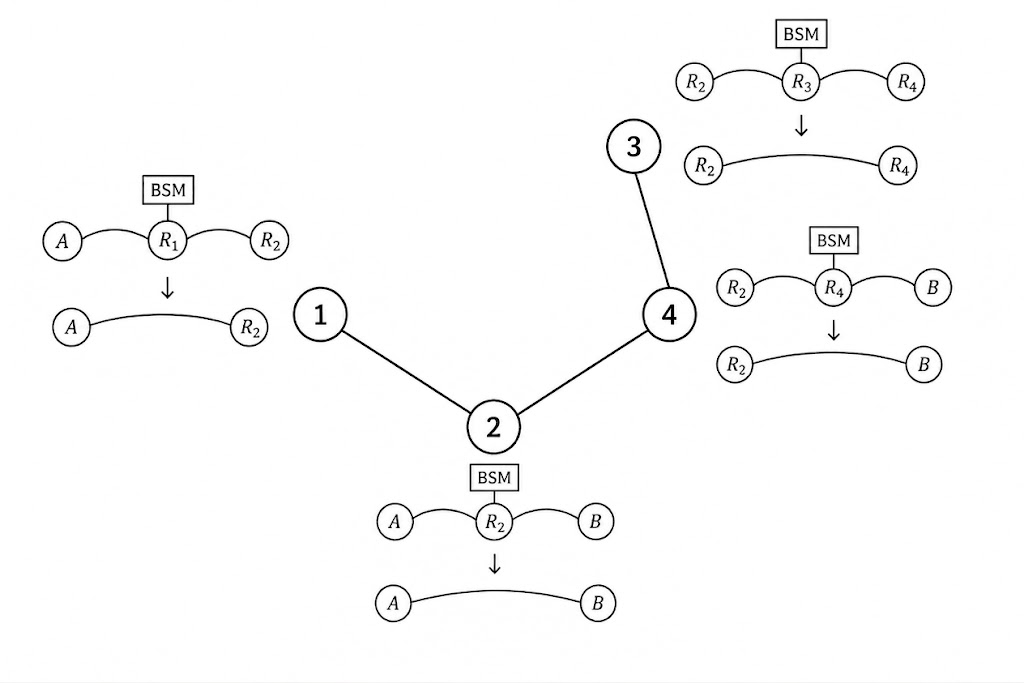}\\(a)
    \end{minipage}
    \hspace{0.05\textwidth}
    \begin{minipage}[b]{0.24\textwidth}
        \centering
        \includegraphics[width=\linewidth]{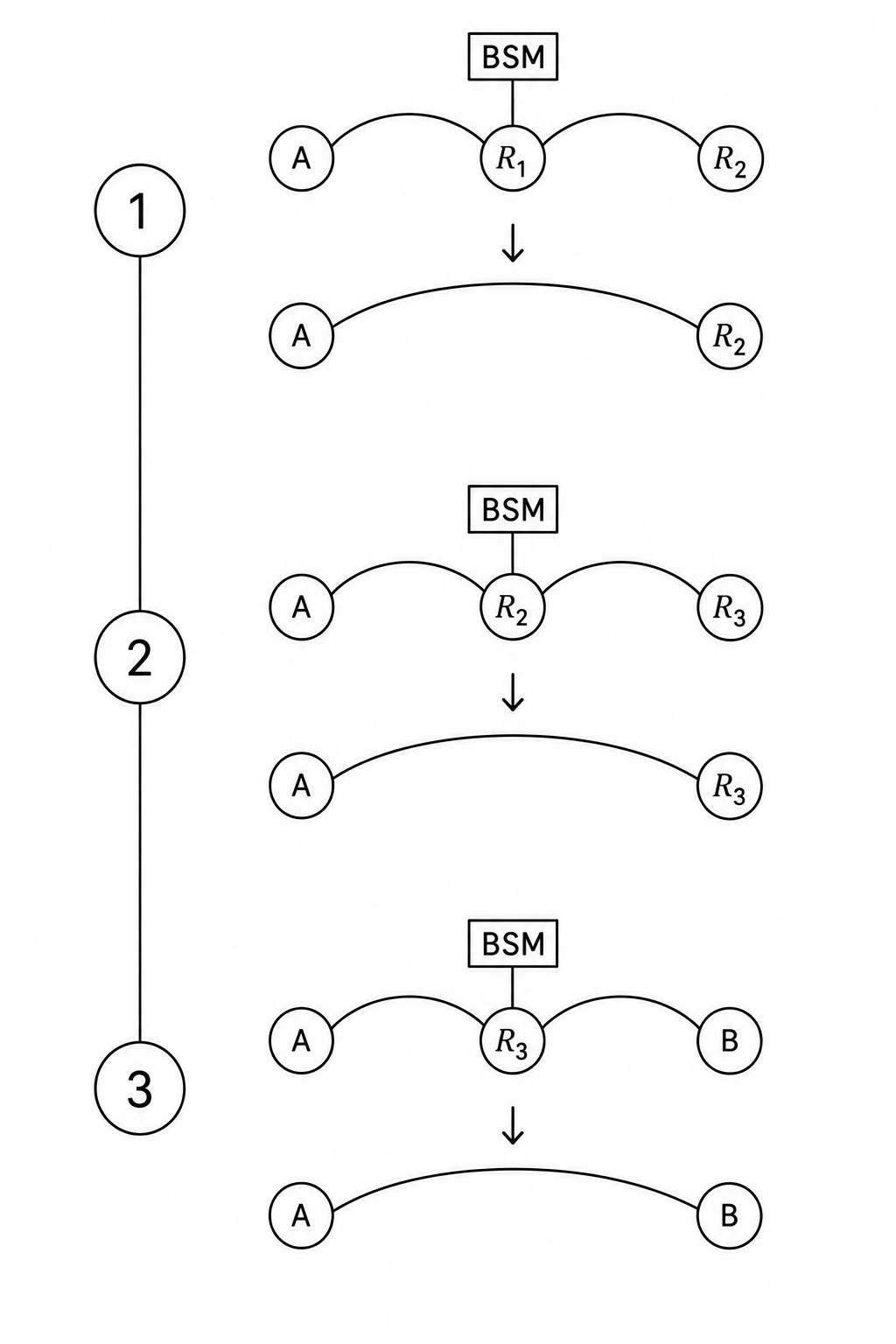}\\(b)
    \end{minipage}

    \par\bigskip

    \begin{minipage}[b]{0.47\textwidth}
        \centering
        \includegraphics[width=\linewidth]{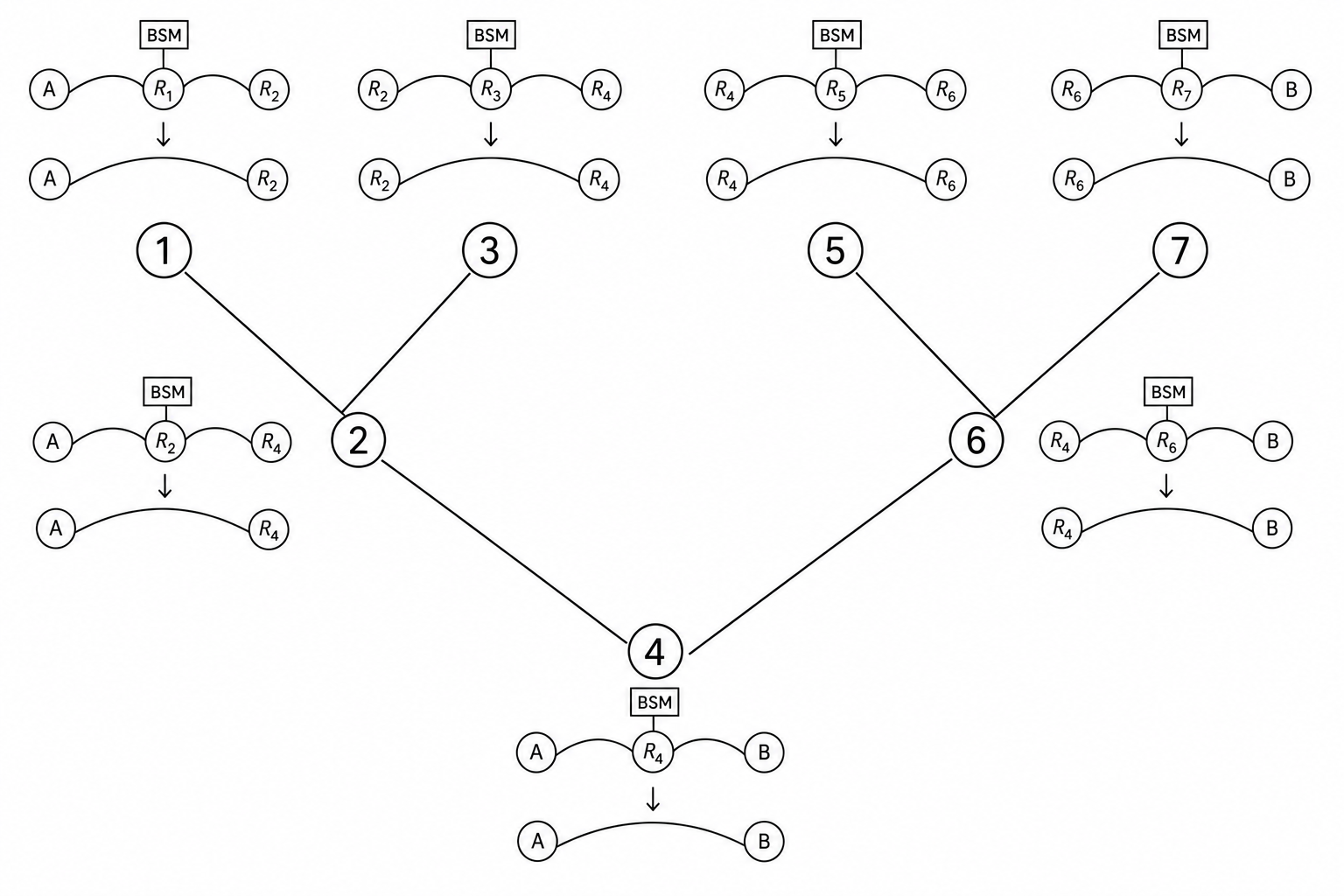}\\(c)
    \end{minipage}
    \hspace{0.05\textwidth}
    \begin{minipage}[b]{0.46\textwidth}
        \centering
        \includegraphics[width=\linewidth]{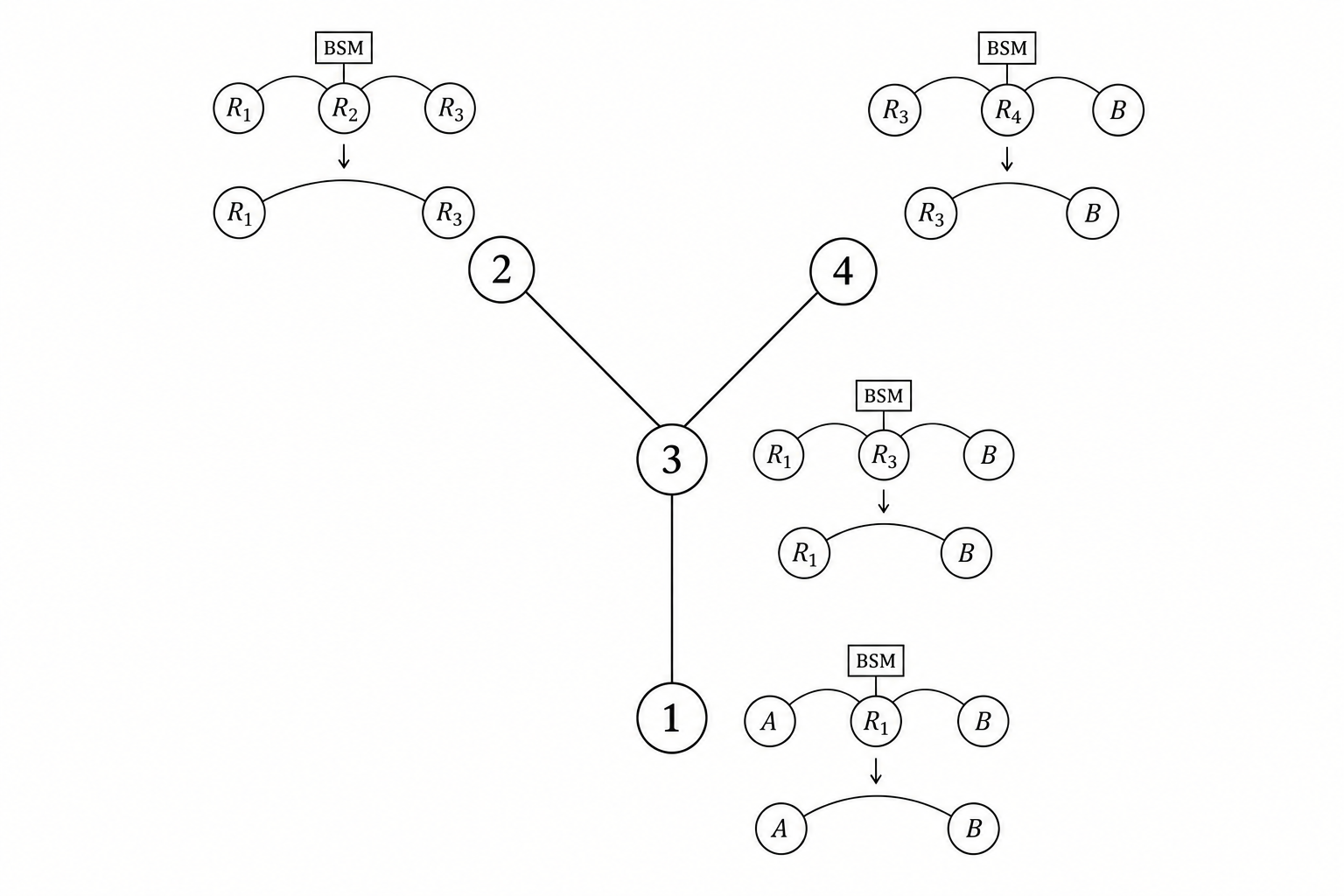}\\(d)
    \end{minipage}

    \caption{Swapping trees. Each repeater is labelled by its number. Child nodes are drawn above their parents and connected by lines. A repeater attempts a swap once the relevant links have generated ebits and all its descendants have swapped successfully. Beside each node is a depiction of the swap attempted at that repeater. (a) A successive swapping strategy with $N = 4$. (b) Linear swapping with $N = 3$. (c) Nested swapping with $N = 7$. (d) The optimal swapping tree for the chain in Figure~\ref{fig:SimpleChain}.}
    \label{fig:Trees}
\end{figure*}

Successive swapping strategies therefore have a natural binary-tree structure \cite{Ghaderibaneh_2022}.
We place $R_{k_{AB}}$ at the base, or root, of the tree.
If $k_{AB} \neq 1$, $R_{k_{AB}}$ has a descendant tree representing the strategy that generates $A\text{--}R_{k_{AB}}$ ebits.
Likewise, if $k_{AB} \neq N$, $R_{k_{AB}}$ has a descendant tree representing the strategy that generates $R_{k_{AB}}\text{--}B$ ebits.
A repeater attempts a swap once the ebits it needs have been formed by successful swaps at its descendants.
Figure~\ref{fig:Trees}(a) shows a simple example of such a tree.



\par
We write a swapping tree as a list of $N$ elements in which, for every $n \in \left\{1, 2, \dots, N\right\}$, the $n$th element is the set of labels of $R_{n}$'s children.
For instance, the tree in Figure~\ref{fig:Trees}(a) is written $\left(\left\{\right\}, \left\{1, 4\right\}, \left\{\right\}, \left\{3\right\}\right)$.
Algorithm~\ref{alg:TreeNotation} in Appendix~\ref{app:algos} converts a tree into this notation. 
\par
This notation makes clear how the repeaters can co-ordinate a successive swapping strategy locally.
A repeater attempts a swap whenever it shares an ebit with a node on each side and each ebit was formed by a swap at the child on that side (or, if there is no child on that side, generated directly by the link).
For instance, the fourth element of the list for Figure~\ref{fig:Trees}(a) is $\left\{3\right\}$, so $R_{4}$ attempts a swap whenever it shares an ebit with a node to its right and an ebit, formed by a swap at $R_{3}$, with a node to its left.
Each repeater must therefore know which swaps formed the relevant ebits or, equivalently, which nodes it shares ebits with.
Repeaters could achieve this by sending additional classical messages after successful swaps.
\par
Alternatively, we could list the levels of the tree, starting with the level farthest from the root, putting levels that contain several repeaters in square brackets.
In this notation, the tree in Figure~\ref{fig:Trees}(a) is written $\left(3, \left[1, 4\right], 2\right)$, which makes it easier to see one order in which the swaps could be performed.
However, although we call these strategies ‘successive’ and speak of ‘swapping orders’, the swaps do not, in general, have to follow a single total order.
Rather, the order is partial, and some pairs of swaps may even be space-like separated.
For instance, in Figure~\ref{fig:Trees}(a) the swap at $R_{2}$ must come last and the swap at $R_{4}$ must come after the swap at $R_{3}$ but, otherwise, all orders are allowed.
The possible global swapping orders are therefore $\left(1, 3, 4, 2\right)$, $\left(3, 1, 4, 2\right)$ and $\left(3, 4, 1, 2\right)$.
Because this notation suggests a total order that does not exist, we do not use it further.

\subsubsection{The entanglement distribution rate}
For any two nodes $X$ and $Y$ between which the strategy produces ebits, let $M_{XY}$ be the number of $X\text{--}Y$ ebits produced over a period of length $T$.
We then have
\begin{equation}
M_{XY} \sim \mathrm{B}\left(\min\left(\left\{M_{XR_{k_{XY}}}, M_{R_{k_{XY}}Y}\right\}\right), p_{k_{XY}}\right)
\end{equation}
and, in particular,
\begin{equation}
    M_{AB} \sim \mathrm{B}\left(\min\left(\left\{M_{AR_{k_{AB}}}, M_{R_{k_{AB}}B}\right\}\right), p_{k_{AB}}\right)\text{.}
\end{equation}
Over a sufficiently long period of length $T$, for all such $X$ and $Y$, we can approximate $\frac{M_{XY}}{T}$ by its long-run average rate $r_{XY}$, where
\begin{equation}
    r_{XY} = p_{k_{XY}}\min\left(\left\{r_{XR_{k_{XY}}}, r_{R_{k_{XY}}Y}\right\}\right)\text{.}\label{rateCalculation}
\end{equation}
For the tree shown in Figure~\ref{fig:Trees}(a), for example, $r_{AB}$ is given by
\begin{align}
    r_{AB} &= p_{2}\min\left(\left\{r_{AR_{2}}, r_{R_{2}B}\right\}\right) \nonumber \\
    &= p_{2}\min(\{p_{1}\min\left(\left\{r_{AR_{1}}, r_{R_{1}R_{2}}\right\}\right), \nonumber \\
    & \phantom{(= p_{2}\min(\{} p_{4}\min\left(\left\{r_{R_{2}R_{4}}, r_{R_{4}B}\right\}\right)\}) \nonumber \\
    &= p_{2}\min(\{p_{1}\min\left(\left\{r_{AR_{1}}, r_{R_{1}R_{2}}\right\}\right), \nonumber \\
    & \phantom{(= p_{2}\min(\{} p_{4}\min(\{p_{3}\min\left(\left\{r_{R_{2}R_{3}}, r_{R_{3}R_{4}}\right\}\right), \nonumber \\
    & \phantom{(= p_{2}\min(\{p_{4}\min(\{}r_{R_{4}B}\})\})\text{.}
\end{align}

\section{Deterministic swapping strategies}\label{Optimal}

\subsection{Linear swapping}

The simplest successive strategy is probably linear swapping, in which swaps take place one after another from one end of the chain (say $A$’s end) to the other.
That is, its tree is $\left(\left\{\right\}, \left\{1\right\}, \dots, \left\{N-2\right\}, \left\{N-1\right\}\right)$.
Figure~\ref{fig:Trees}(b) shows an example.
In the homogeneous case, where every repeater has the same swap success probability $p \in \left(0, 1\right]$ and every link the same rate $r \in \left(0, \infty\right)$, linear swapping gives
\begin{equation}
    r_{AB} = p^{N}r\text{,}
\end{equation}
the same rate as simultaneous swapping (Equation~\ref{SimultaneousRate}).
Linear swapping is therefore the least effective successive strategy in this case.
\par

\subsection{Nested swapping}

Another simple successive strategy is nested swapping.
It places $R_{k_{AB}}$ as close  as possible to the centre of the chain.
Then, if needed, $R_{k_{AR_{k_{AB}}}}$ and $R_{k_{R_{k_{AB}}B}}$ are placed as close as possible to the centres of the chains between $A$ and $R_{k_{AB}}$ and between $R_{k_{AB}}$ and $B$, respectively, and so on.
In other words, nested swapping chooses a balanced tree, in which, at every swap, the numbers of repeaters on the two sides differ by at most one. Such a tree has the smallest possible height, $\lceil \log_{2}\left(N+1\right) \rceil$ levels of swaps, and is a perfect binary tree when $N+1$ is a power of $2$.
Figure~\ref{fig:Trees}(c) shows an example.
Algorithm~\ref{alg:NestedRate} computes the nested swapping tree and its end-to-end rate in $\Theta\left(N\right)$ time and space.
In the homogeneous case, this is the most effective deterministic strategy \cite{OptimalStochastic}, and
\begin{equation}
    r_{AB} = p^{\lceil \log_{2}\left(N+1\right) \rceil}r\text{.}\label{NestedHomogeneousRate}
\end{equation}

\subsection{VoraSwap}

Mai et al.~\cite{mai2025optimalordersentanglementswapping} propose VoraSwap (short for voracious swapping), an algorithm for finding better swapping trees than nested swapping.
It builds a global swapping order by always performing the next swap at the repeater that can swap at the highest rate. Mai et al. do not specify how to break ties, although the choice can change the resulting rate; our implementation chooses the leftmost such repeater.
VoraSwap then uses whichever of this greedy strategy and nested swapping gives the higher end-to-end rate.
\par
A basic implementation of VoraSwap takes $\Theta\left(N^{2}\right)$ time and $\Theta\left(N\right)$ space.
Using a priority queue, we reduce the time to $\Theta\left(N\log\left(N\right)\right)$ without changing the space needed.
Algorithm~\ref{alg:VoraSwapRate} gives the details.

\subsection{Optimal deterministic swapping}\label{OptimalDeterministic}

\subsubsection{The technique}

The number of possible swapping trees is $C_{N} = \frac{{2N \choose N}}{N+1}$, the $N$th Catalan number \cite{Stanley_2015}.
Mai et al.~\cite{mai2025optimalordersentanglementswapping} state this without proof; we give a proof in Appendix~\ref{TreeCombinatorics}.
Because the Catalan numbers grow exponentially, a brute-force search of all trees is infeasible for long chains.
We now show how dynamic programming can be used to find an optimal swapping tree \cite{2025ITNet..33..146C}.
\par
For all $\left(X, Y\right) \in V^{2}$ with $X < Y$, let $r_{XY}$ be the highest long-run rate at which a fixed swapping tree can produce $X\text{–}Y$ ebits.
For each such pair that is not neighbouring, let $R_{k_{XY}}$ denote the lowest node between $X$ and $Y$ which can perform the final swap to achieve this rate.
We can calculate these values inductively.
\par
If $X$ and $Y$ are neighbours, $r_{XY}$ is simply the rate of the link between them.
Suppose that, for some $n \in \left\{0, 1, 2, \dots\right\}$, for all $\left(X, Y\right) \in V^{2}$ with $X < Y$ and exactly $n$ nodes strictly between $X$ and $Y$, we know $r_{XY}$, and $k_{XY}$ for every such pair that is not neighbouring.
Then, for all $\left(X, Y\right) \in V^{2}$ with $X < Y$ and exactly $n+1$ nodes strictly between $X$ and $Y$,
\begin{equation}\label{DynamicRate}
    r_{XY} = \max_{k \in \left\{k \in \mathbb{N} \mid X < R_{k} < Y\right\}}p_{k}\min\left(\left\{r_{XR_{k}}, r_{R_{k}Y}\right\}\right)
\end{equation}
and
\begin{equation}\label{DynamicArgument}
    k_{XY} = \argmax_{k \in \left\{k \in \mathbb{N} \mid X < R_{k} < Y\right\}}p_{k}\min\left(\left\{r_{XR_{k}}, r_{R_{k}Y}\right\}\right)\text{,}
\end{equation}
where, in a tie, $\argmax$ takes the lowest option available.

\subsubsection{Computational complexity}

Algorithm~\ref{alg:OptimalSwapping} gives a basic description of this process.
This implementation takes $\Theta\left(N^{3}\right)$ time and $\Theta\left(N^{2}\right)$ space.
However, we can reduce the time complexity to $\Theta\left(N^{2}\right)$ without changing the space needed.
We call this faster implementation FastOpt.
Unlike FastHED (Section~\ref{FastHEDSection}), FastOpt considers every possible split, so it always finds the same tree as Algorithm~\ref{alg:OptimalSwapping}.
\par
This speed-up relies on two inequalities: for any $\left(X, Z, Z', Y\right) \in V^{4}$ with $X < Z \leq Z' < Y$,
\begin{equation}
    r_{XZ} \geq r_{XZ'}
\end{equation}
and
\begin{equation}
    r_{ZY} \leq r_{Z'Y}\text{.}
\end{equation}
To prove the first, it suffices to take $Z'$ to be the node immediately to the right of $Z$ and apply the result repeatedly. In an optimal tree for producing $X\text{--}Z'$ ebits, the link between $Z$ and $Z'$ is a leaf, and its parent is the swap at $Z$. Remove that leaf and its parent, putting the parent's other child in the parent's place. That child produces ebits at a rate at least equal to its parent's, since $p\min\left(\left\{u, v\right\}\right) \leq u$ for any $p \in \left(0, 1\right]$ and $u, v \geq 0$, and each swap's rate is non-decreasing in the rates of its inputs. The result is a tree for producing $X\text{--}Z$ ebits with rate at least $r_{XZ'}$, so $r_{XZ} \geq r_{XZ'}$. The second inequality follows in the same way, removing the leftmost link instead.
Given such $X$ and $Y$, there is then a crossover point $R_{t} \in \left\{X, R_{m\left(X\right)+1}, \dots, R_{m\left(Y\right)-1}\right\}$ such that, for every $k \in \left\{m\left(X\right)+1, \dots, t\right\}$,  $r_{XR_{k}} \geq r_{R_{k}Y}$ and, for every $k \in \left\{t+1, \dots, m\left(Y\right)-1\right\}$, $r_{XR_{k}} < r_{R_{k}Y}$.
The minimum in Equation~\ref{DynamicRate} is therefore $r_{R_{k}Y}$ if $k \leq t$ and $r_{XR_{k}}$ if $k>t$, so the optimum is the larger of two range maxima:
\begin{equation}
    \max_{k \in \left\{m\left(X\right) + 1, \dots, t\right\}}p_{k}r_{R_{k}Y}
\end{equation}
and
\begin{equation}
\max_{k \in \left\{t+1, \dots, m\left(Y\right)-1\right\}}p_{k}r_{XR_{k}}\text{.}
\end{equation}
\par
As the table is filled in order of increasing segment length, both ranges move in one direction only: for fixed $X$, the crossover $R_{t}$ can only move right as $Y$ increases, and for fixed $Y$, it can only move left as $X$ decreases.
We can therefore track each crossover with a pointer that never moves backwards, and each range maximum with a double-ended queue whose values are kept in decreasing order.
Each pointer moves at most $N$ times in total, and each entry joins and leaves its queue at most once, so the amortized cost per segment is $\Theta(1)$.
Since there are $\Theta(N^2)$ segments, the total running time is $\Theta(N^2)$.
Algorithm~\ref{alg:ComputeOptimalDP} describes FastOpt.

\par
\begin{figure}
    \centering
    \includegraphics[width=0.48\textwidth]{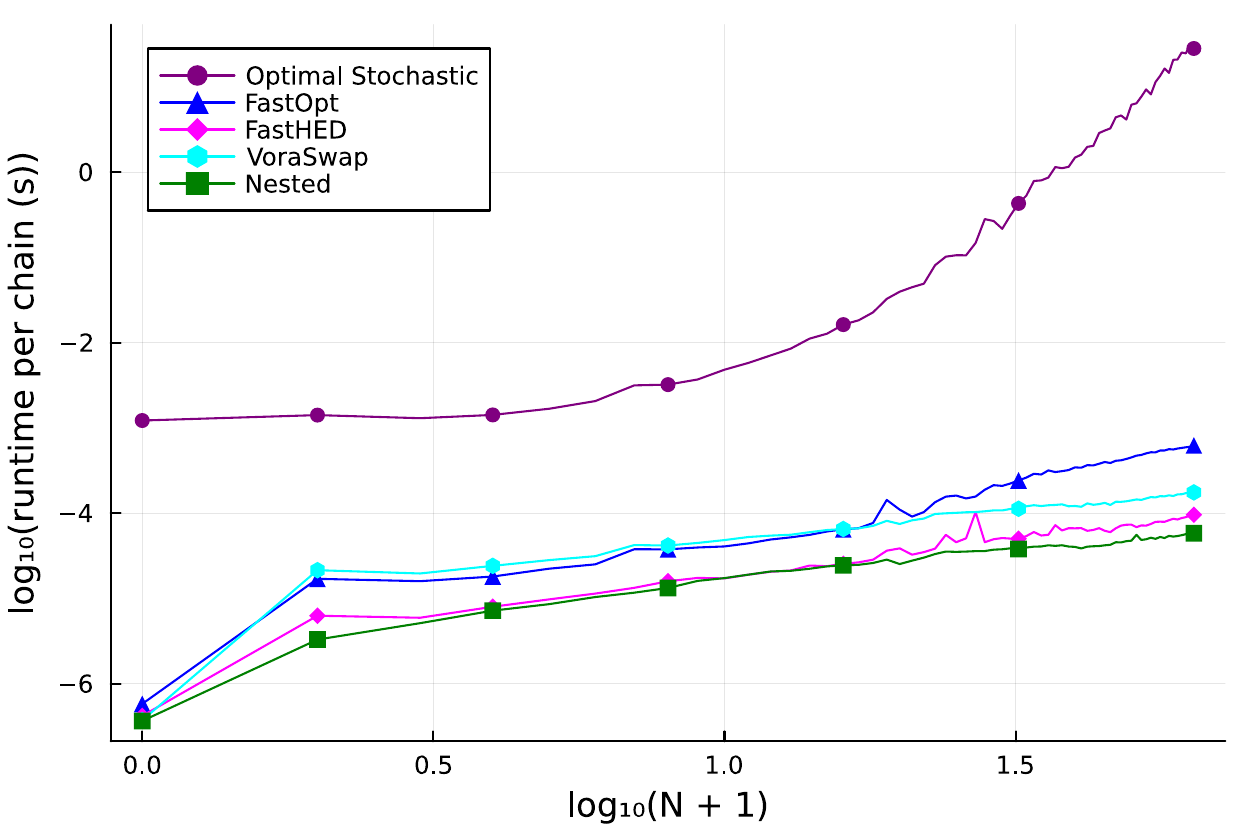}
    \caption{Mean execution time per chain, in seconds, for computing the rates in Figure~\ref{fig:absoluteRate}, as a function of $N$, averaged over $200$ chains for each $N$. We ran the computations on a Microsoft Azure cloud virtual machine running Ubuntu 24.04 LTS (Linux kernel 6.17-azure). The machine had $504\text{GiB}$ of RAM and an Intel Xeon Platinum 8573C processor with $64$ physical cores ($128$ logical threads) and a base clock speed of $2.30\text{GHz}$. We spread the work across $60$ parallel workers, fewer than the number of physical cores, so that no two workers shared a core. To measure the algorithms' speed alone, we ran a warm-up pass on every worker to trigger just-in-time (JIT) compilation, disabled garbage collection while timing each trial, and subtracted any remaining JIT compilation time. For the optimal deterministic strategy and FastHED, the time includes constructing the swap tree as well as computing the rate. We wrote all the simulations in Julia. We used Algorithm~\ref{alg:NestedRate} for nested swapping, Algorithm~\ref{alg:VoraSwapRate} for VoraSwap, Algorithm~\ref{alg:FastHED} for FastHED and Algorithm~\ref{alg:ComputeOptimalDP} (FastOpt) for the optimal deterministic strategy. We solved the linear programme of Dai et al.~\cite{OptimalStochastic} with the HiGHS solver through JuMP.jl, using a single-threaded primal simplex method with presolve enabled and primal and dual feasibility tolerances of $10^{-7}$.}
    \label{fig:runtimePlot}
\end{figure}

Figure~\ref{fig:runtimePlot} shows how the mean running time per chain for computing the rates in Figure~\ref{fig:absoluteRate} varied with $N$, for nested swapping, VoraSwap, FastHED, the optimal deterministic strategy (found with FastOpt) and the optimal stochastic strategy.
As $N$ increases, the gradients of the five curves begin to level off, which on log–log axes indicates polynomial time complexity, as expected.
For each strategy, we fitted a straight line by ordinary least squares to the points with $N \geq 47$.
To three decimal places, the gradients were $7.074$ for the optimal stochastic strategy, $1.294$ for FastOpt, $1.072$ for FastHED, $0.881$ for VoraSwap and $0.692$ for nested swapping.
These gradients need not match the asymptotic exponents, since for $N \leq 63$ lower-order terms may still contribute substantially to the running times.
What matters here is the gap of several orders of magnitude between the optimal stochastic strategy and the rest, and this gap widens with $N$.
Appendix~\ref{StochasticComplexity} estimates the asymptotic cost of the optimal stochastic strategy.

\subsubsection{A simple example}

\begin{figure}
    \centering
    \includegraphics[width=0.48\textwidth]{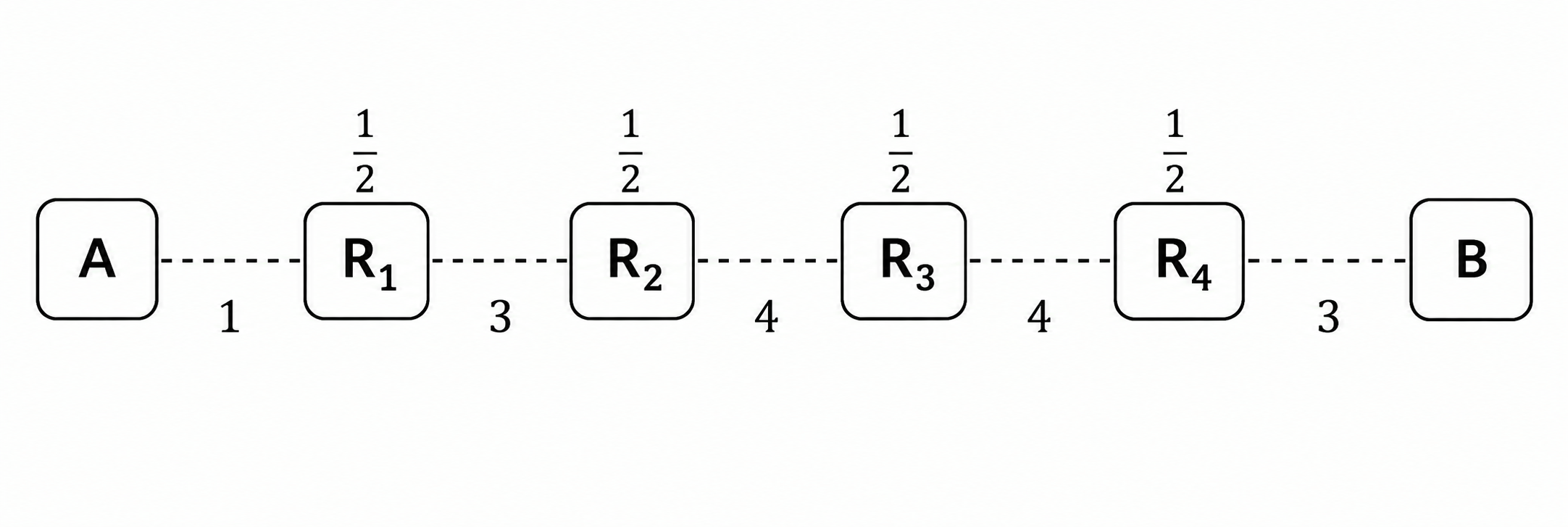}
    \caption{A simple repeater chain, in the style of Figure~\ref{fig:RepeaterChain}.}
    \label{fig:SimpleChain}
\end{figure}

To illustrate this method, consider a simple example.
Suppose $N = 4$, $p_{1} = p_{2} = p_{3} = p_{4} = \frac{1}{2}$ and the link rates are $r_{AR_{1}} = 1$, $r_{R_{1}R_{2}} = 3$, $r_{R_{2}R_{3}} = 4$, $r_{R_{3}R_{4}} = 4$ and $r_{R_{4}B} = 3$ in whatever units of frequency we are using.
Figure~\ref{fig:SimpleChain} shows this chain.
Dynamic programming gives $k_{AR_{2}} = 1$, $r_{AR_{2}} = \frac{1}{2}$, $k_{R_{1}R_{3}} = 2$, $r_{R_{1}R_{3}} = \frac{3}{2}$, $k_{R_{2}R_{4}} = 3$, $r_{R_{2}R_{4}} = 2$, $k_{R_{3}B} = 4$, $r_{R_{3}B} = \frac{3}{2}$, $k_{AR_{3}} = 1$, $r_{AR_{3}} = \frac{1}{2}$, $k_{R_{1}R_{4}} = 2$, $r_{R_{1}R_{4}} = 1$, $k_{R_{2}B} = 4$, $r_{R_{2}B} = 1$, $k_{AR_{4}} = 1$, $r_{AR_{4}} = \frac{1}{2}$, $k_{R_{1}B} = 3$, $r_{R_{1}B} = \frac{3}{4}$, $k_{AB} = 1$ and $r_{AB} = \frac{3}{8}$.
Therefore, the optimal rate is $\frac{3}{8}$ and the optimal tree is $\left(\left\{3\right\}, \left\{\right\}, \left\{2, 4\right\}, \left\{\right\}\right)$, shown in Figure~\ref{fig:Trees}(d).
No other tree achieves this rate.

\par
This optimal deterministic strategy is neither linear nor nested.
Linear swapping from $A$ to $B$ gives a rate of $\frac{1}{16}$ and linear swapping from $B$ to $A$ a rate of $\frac{3}{16}$.
Nested swapping (Algorithm~\ref{alg:NestedRate}) gives a rate of $\frac{1}{4}$; all other balanced swapping trees give a rate of either $\frac{1}{8}$ or $\frac{1}{4}$.
\par
VoraSwap's greedy subroutine chooses to make its first swap at $R_{3}$, which limits the achievable rate to $\frac{1}{4}$.
Algorithm~\ref{alg:VoraSwapRate} gives the tree $\left(\left\{2\right\}, \left\{3\right\}, \left\{\right\}, \left\{1\right\}\right)$ and a rate of $\frac{1}{4}$.

\subsection{FastHED}\label{FastHEDSection}

Cen et al.~\cite{2025ITNet..33..146C} propose FastHED (short for fast heuristic entanglement distribution), a heuristic that speeds up the dynamic-programming recursion of Section ~\ref{OptimalDeterministic} by evaluating only some segments and, within each, only some splits, where a segment's split is the repeater at which its final swap takes place.
It restricts the recursion in Equations \ref{DynamicRate} and \ref{DynamicArgument} in two ways.
First, for a segment from a node $X$ to a node $Y$, FastHED considers only splits near the middle: a repeater $R_{k}$ is a candidate only if
\begin{equation}
    \left|k - \frac{m\left(X\right) + m\left(Y\right)}{2}\right| \leq \left\lfloor w\log_{2}\left(m\left(Y\right) - m\left(X\right)\right)\right\rfloor\text{,}
\end{equation}
where $w > 0$ is a width parameter; we use the default $w = 1$, for which the window is never empty.
Second, instead of filling the table for every segment, FastHED works top-down from $\left(A, B\right)$: it finds the candidate splits for $\left(A, B\right)$, marks the two segments each split produces as needed, and repeats for those segments.
The recursion is then applied only to the marked segments, and only over their candidate splits.
The tree is read off from the stored splits as before.
\par
FastHED searches a subset of the swapping trees, so its rate never exceeds the optimal deterministic rate.
The two coincide whenever the window contains an optimal split of every marked segment.
The window of a segment of at most six links contains every split, so FastHED always finds the optimal tree on chains of up to six links; for longer chains, the window excludes splits far from the centre.
\par
Cen et al. do not fix how to break ties or how to round the window's endpoints.
Our implementation breaks ties in favour of the lowest $k$, as in Equation~\ref{DynamicArgument}, and rounds the window inwards to whole repeater indices.
Algorithm~\ref{alg:FastHED} gives the details.

\section{Comparison of end-to-end rates}\label{Comparison}

\subsection{Homogeneous chains}\label{Homogeneous}

On homogeneous chains, where $p_{1} = \dots = p_{N} = p$ and $r_{AR_{1}} = r_{R_{1}R_{2}} = \dots = r_{R_{N}B} = r$, for some $p$ and $r$, nested swapping, VoraSwap, FastHED and the optimal deterministic strategy all achieve the end-to-end rate given by Equation~\ref{NestedHomogeneousRate}.
If $N \neq 0$, the end-to-end rate of the optimal stochastic strategy is then
\begin{equation}
    \frac{\left(N+1 - \xi\left(N+1\right)\right)rp^{n+1}}{2\left(N+1-2^{n}\right) + \left(2^{n+1} - N - 1 - \xi\left(N+1\right)\right)p}\text{,}
\end{equation}
where
\begin{equation}
    n = \lceil \log_{2}\left(N+1\right) \rceil - 1
\end{equation}
and $\xi\left(N+1\right) = 0$ if $N$ is odd and $\xi\left(N+1\right) = 1$ if $N$ is even \cite{OptimalStochastic}.
\par
Therefore, for large $N$, the ratio of the optimal deterministic to the optimal stochastic rate is approximately
\begin{equation}
    1 - \left(1-p\right)\left(\frac{2^{n+1}}{N} - 1\right)\text{.}
\end{equation}
So when $N+1$ is just above a large power of $2$, the ratio is about $p$.
As $N$ increases, the ratio increases, converging to $1$ as $N+1$ reaches the next power of $2$, then drops sharply to about $p$ again.

\subsection{Random chains model}

Real chains are not homogeneous.
Even if all the repeaters have the same swap success probability, the links will almost certainly have different rates, because the rate–loss trade-off makes longer links generate entanglement more slowly \cite{Pirandola_2017} and links in real networks differ in length.
\par
A standard model of network geometry is the Waxman network \cite{Waxman}.
It has two parameters: $\beta \in \left(0, 1\right]$ and $x_{0} \in \left(0, \infty\right)$.
In this model, two distinct nodes a distance $x$ apart are linked with probability $\beta\exp\left(-\frac{x}{x_{0}}\right)$, so nearby nodes are more likely to be linked than distant ones.
\par
For any positive distance $x$, the area of an annulus with inner radius $x$ and outer radius $x + \,dx$, where $\,dx$ is an infinitesimal distance increment, is directly proportional to $x\,dx$.
Hence, in a Waxman network whose nodes are distributed uniformly and independently over a square, in the limit where the side length is much greater than $x_{0}$ and edge effects vanish, the probability density function $q$ of the length of a link chosen uniformly at random from all links satisfies
\begin{equation}
    q\left(x\right) \propto x\exp\left(-\frac{x}{x_{0}}\right)
\end{equation}
for any positive length $x$.
Normalizing, we see that, for any such $x$,
\begin{equation}
    q\left(x\right) = \frac{x\exp\left(-\frac{x}{x_{0}}\right)}{x_{0}^{2}}\text{.}
\end{equation}
That is, the link length is a gamma random variable with shape parameter $2$ and scale parameter $x_{0}$, so its mode is $x_{0}$, its mean $2x_{0}$ and its variance $2x_{0}^{2}$.
\par
Motivated by this, we assume that the link lengths in the chain are independent and identically distributed gamma random variables with shape parameter $2$ and scale parameter $x_{0}$.
Roughly, the model reflects two facts: nearby nodes are more likely to be linked, but distant pairs of nodes are more numerous. It describes the lengths of individual links, not of the links along a route chosen through a network, which routing would bias towards shorter links. Because the link lengths do not depend on $N$, the mean total length of a chain, $2\left(N+1\right)x_{0}$, grows with $N$: in our comparisons, adding repeaters lengthens the route rather than subdividing a fixed distance.
If a link connecting nodes $X$ and $Y$ has length $x_{XY}$, we set
\begin{equation}
    r_{XY} = r_{0}10^{-\frac{\gamma x_{XY}}{10}}\text{,}
\end{equation}
where the constant $r_{0}$ is the rate at which neighbouring nodes would generate ebits over a link of zero length, and, following Pirandola et al.~\cite{Pirandola_2017}, $\gamma$ is $0.2$ decibels per kilometre.
\par
Increasing $x_{0}$ tends to make the chain more heterogeneous.
For two pairs of neighbouring nodes, $\left(X, Y\right)$ and $\left(X', Y'\right)$,
\begin{equation}
    \frac{r_{XY}}{r_{X'Y'}} = \frac{10^{-\frac{\gamma x_{XY}}{10}}}{10^{-\frac{\gamma x_{X' Y'}}{10}}}\text{.}
\end{equation}
For any $k \in \left(0, \infty\right)$, replacing $x_{0}$ with $kx_{0}$ is equivalent to replacing the distribution of $x_{XY}$ and $x_{X'Y'}$ with the distribution of $kx_{XY}$ and $kx_{X'Y'}$, respectively.
Therefore, the distribution of $\frac{r_{XY}}{r_{X'Y'}}$ is replaced by the distribution of
\begin{equation}
\frac{10^{-\frac{\gamma kx_{XY}}{10}}}{10^{-\frac{\gamma kx_{X' Y'}}{10}}} = \left(\frac{r_{XY}}{r_{X'Y'}}\right)^{k}\text{.}
\end{equation}
So if $k > 1$, the link rates will tend to become more heterogeneous.
In the limit where $k \to 0$, the link lengths will almost certainly all be approximately $0$, resulting in homogeneous link rates of $r_{0}$.

\subsection{Results}\label{RateResults}

We summarize the main findings before discussing them in turn.
First, the optimal deterministic strategy achieves a large fraction of the optimal stochastic rate, and once the link rates are heterogeneous enough, that fraction rises as they become more heterogeneous.
Second, FastHED comes close to the optimal deterministic strategy when link rates are fairly homogeneous, and VoraSwap when they are highly heterogeneous.
Third, all four deterministic strategies do better, relative to the optimal stochastic strategy, as the swap success probability rises.
Fourth, when swap success probabilities differ between repeaters, variants of VoraSwap that give them less weight do better than VoraSwap itself.
\par
Figure~\ref{fig:absoluteRate} in Appendix~\ref{SuppFigures} shows the empirical mean performance over $1{\small,}000$ trials of some of the strategies we have described for $N \in \left\{0, 1\dots, 63\right\}$, $x_{0} = 10\text{km}$ and $p_{1} = \dots = p_{N} = \frac{1}{2}$.
Naturally, the optimal stochastic strategy performs best, followed by the optimal deterministic strategy, FastHED, VoraSwap and nested swapping, in that order.
We omit linear swapping and simultaneous swapping here because they perform much worse than the other strategies on longer chains.
Inevitably, all rates decline as $N$ increases.

\par
\begin{figure}
    \centering
    \includegraphics[width=0.49\textwidth]{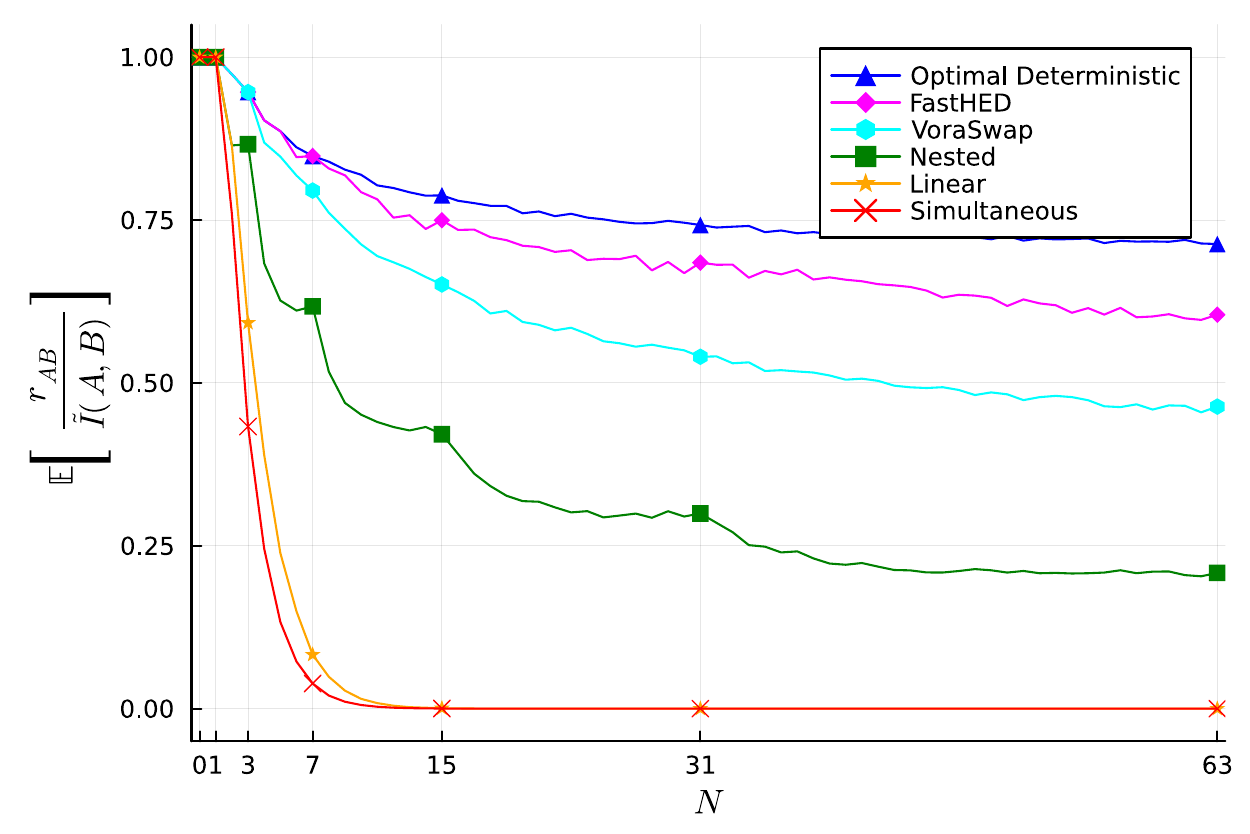}
    \caption{The empirical mean of the per-chain ratio $\frac{r_{AB}}{\tilde{I}\left(A, B\right)}$ for the deterministic strategies in Figure~\ref{fig:absoluteRate}, with linear and simultaneous swapping added. Each point is the mean over $1{,}000$ random chains for that value of $N$. Here and in later figures, $\mathbb{E}$ in an axis label denotes the empirical mean over random chains and, where an ebit age appears inside it, also over the end-to-end ebits delivered in the simulated measurement windows for each chain (Appendix~\ref{AgeSampling}). Lines and markers are as in Figure~\ref{fig:absoluteRate}.}
    \label{fig:relativeRate}
\end{figure}

Figure~\ref{fig:relativeRate} shows the end-to-end rates of the deterministic strategies as a proportion of that of the optimal stochastic strategy.
At $N = 63$, the optimal deterministic strategy still achieves about $70\%$ of the optimal stochastic rate.
When $N$ is small, all of the strategies perform similarly.
As $N$ grows, so does the number of possible swapping trees, and clear gaps open up between the optimal stochastic strategy, the optimal deterministic strategy, FastHED, VoraSwap and nested swapping.
We also see similar behaviour to that described in Section~\ref{Homogeneous}, especially for nested swapping: as $N+1$ approaches a power of $2$ from below, the average end-to-end rate as a fraction of that of the optimal stochastic protocol levels off or even rises, then drops sharply as $N+1$ passes that power of $2$.
Because their performance decays so rapidly with $N$, we do not consider linear or simultaneous swapping further.

\par
\begin{figure*}
    \centering
    \adjustbox{trim=0 {.5\height} 0 0,clip}{\includegraphics[height=0.5\textheight]{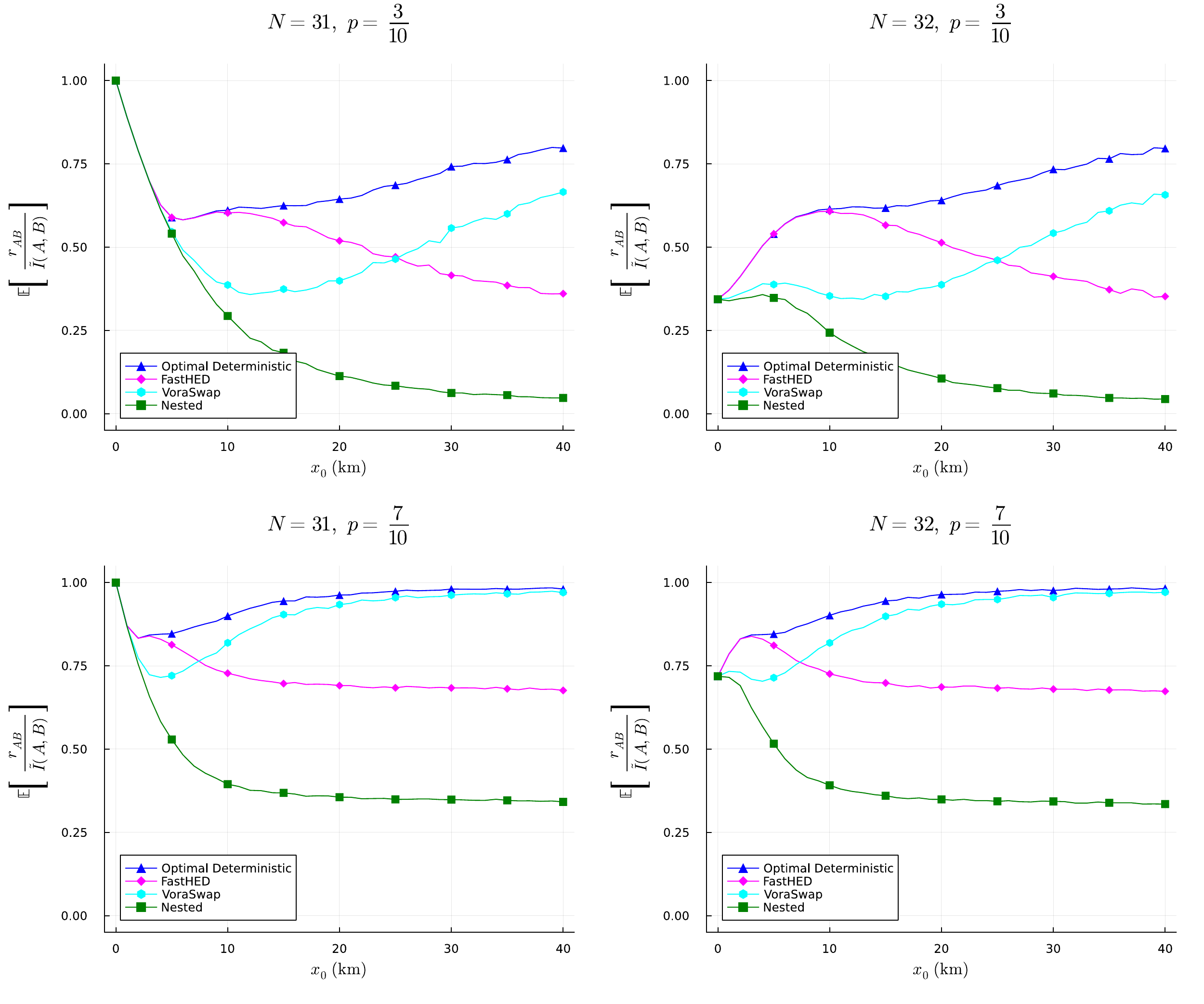}}\\[4pt]
    \includegraphics[height=0.28\textheight]{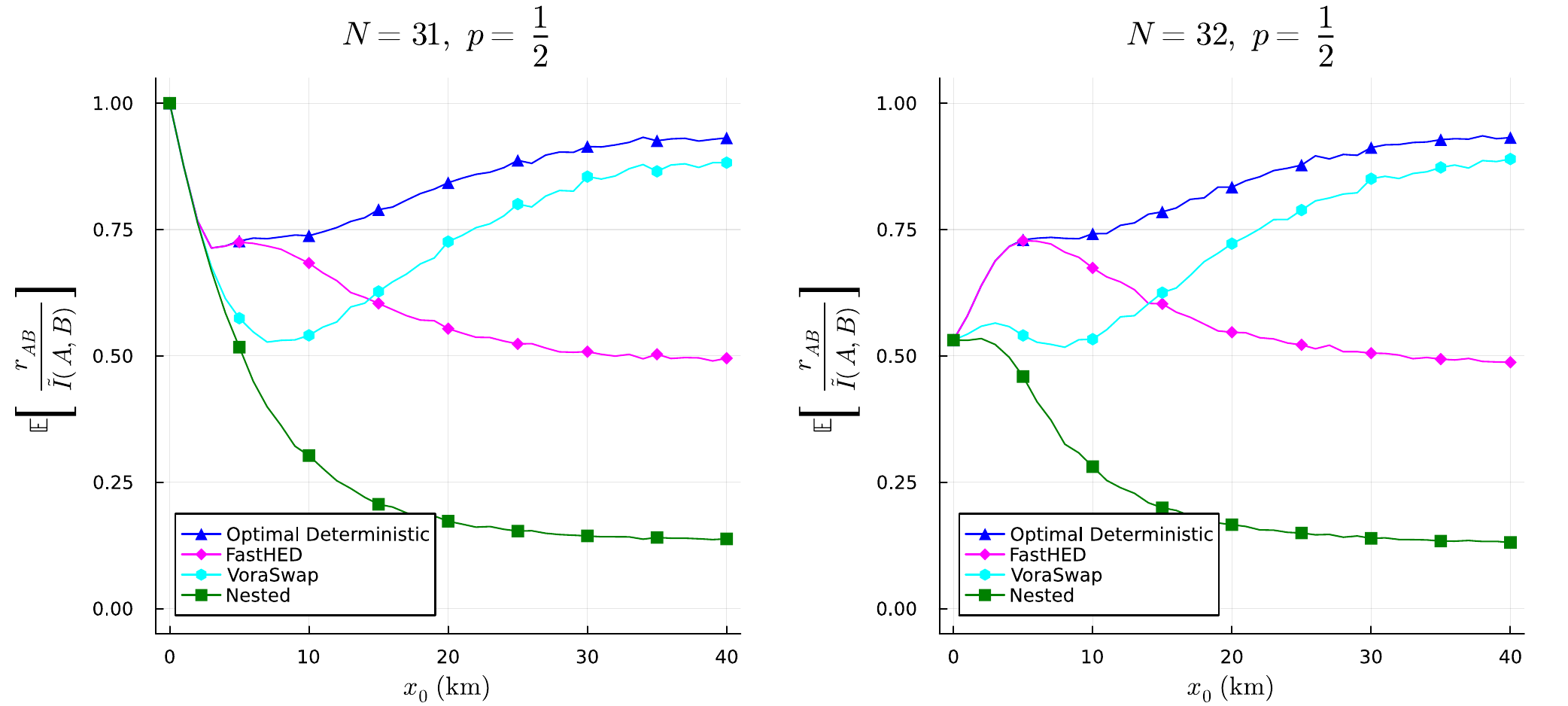}\\[4pt]
    \adjustbox{trim=0 0 0 {.5\height},clip}{\includegraphics[height=0.5\textheight]{x0_continuous_sweep_2x2_grid_lines.pdf}}
    \caption{The performance of the optimal deterministic strategy, FastHED, VoraSwap and nested swapping relative to the optimal stochastic strategy, as in Figure~\ref{fig:relativeRate}, for $x_{0} \in \left\{0, 1\text{km}, 2\text{km}, \dots, 40\text{km}\right\}$, for $N = 31$ (left-hand panels) and $N = 32$ (right-hand panels). From top to bottom, the rows have $p_{1} = \dots = p_{N} = \frac{3}{10}$, $\frac{1}{2}$ and $\frac{7}{10}$. Each point is the mean of the per-chain ratio over $1{,}000$ random chains, generated independently for each combination of $p$, $N$ and $x_{0}$. Lines are as in Figure~\ref{fig:absoluteRate}, with markers placed at $x_{0}$ increments of $5$ kilometres.}
    \label{fig:x0Sweep}
\end{figure*}

Figure~\ref{fig:RelativeRatesGrid} in Appendix~\ref{SuppFigures} shows analogous plots for different swap success probabilities and link-length scales; Figure~\ref{fig:x0Sweep} shows the same trends more clearly.
These show several features not seen in Figure~\ref{fig:relativeRate}, which we discuss in turn.

\par
First, relative to the optimal stochastic strategy, nested swapping and FastHED tend to do better when $x_{0}$ is small, whereas VoraSwap and the optimal deterministic strategy tend to do better when $x_{0}$ is large.
The latter tendency cannot in general be monotonic because in the homogeneous limit where $x_{0}$ goes to $0$, the four deterministic strategies behave as described in Section~\ref{Homogeneous}.
In that limit, for some values of $N$, all four perform better than in the heterogeneous cases of Figure~\ref{fig:RelativeRatesGrid}.
Even so, although for some values of $N$ the relative performance of the optimal deterministic strategy and VoraSwap first falls as $x_{0}$ rises from $0$, it then recovers as $x_{0}$ increases further.
\par
The middle row of Figure~\ref{fig:x0Sweep}, where $p_{1} = \dots = p_{N} = \frac{1}{2}$, shows this behaviour more clearly.
In its left-hand panel, $N+1$ is a power of $2$, so all four strategies match the optimal stochastic strategy in the homogeneous limit.
Nested swapping falls behind at once; FastHED follows the optimal deterministic strategy closely at first, then falls behind; and the other two dip at first, then improve.
The right-hand panel is similar.
Here, $N + 1$ is just above a power of $2$, so as $x_{0} \to 0$ the relative rates of all four converge to just over $\frac{1}{2}$, the swap success probability.
As $x_{0}$ increases, the strategies diverge in a similar way, with the optimal deterministic strategy and VoraSwap improving once the link rates are heterogeneous enough.
Again, FastHED performs almost as well as the optimal deterministic strategy until the link rates become too heterogeneous.

\par
This behaviour is to be expected.
Nested swapping prioritizes a balanced tree, which minimizes the number of factors of the swap success probability that suppress the end-to-end rate.
In highly homogeneous chains, this number is the only important influence on a tree’s end-to-end rate.
When link rates are heterogeneous, however, ebits from slower links are scarcer and therefore more valuable.
Nested swapping ignores this, so it is no surprise that its relative performance declines as $x_{0}$ increases.
FastHED is less rigid: it chooses among several fairly balanced trees.
This works well when link rates are fairly homogeneous. When they are highly heterogeneous, however, it becomes important to husband the scarcer ebits, even at the cost of a very lopsided tree, which FastHED cannot do.
The optimal deterministic strategy, and to a lesser degree VoraSwap, take both effects into account.
Moreover, when link rates vary widely, a few bottleneck links are likely to limit the end-to-end rate, and a single swapping tree that uses nearly all their capacity could achieve almost the rate of the optimal stochastic strategy.
This may explain why the optimal deterministic strategy and VoraSwap improve, relative to the optimal stochastic strategy, as $x_{0}$ increases.
\par
Second, the higher the swap success probability, the lower the values of $x_{0}$ at which this transition from the homogeneous to the heterogeneous regime appears to occur.
The other two rows of Figure~\ref{fig:x0Sweep} show this more clearly.
We suggest that, when the swap success probability is lower, the number of its factors in the end-to-end rate matters more than the variation in link rates, so the transition occurs at higher values of $x_{0}$.

\par
Third, all four deterministic strategies tend to perform better, relative to the optimal stochastic strategy, as the swap success probability increases.
In the limit where swaps always succeed, every strategy we have discussed achieves the same rate: that of the slowest link.
It is only the possibility of swaps failing that lets some of these strategies outperform others.
\par
Fourth, the qualitative behaviour described at the end of Section~\ref{Homogeneous} is more pronounced at lower swap success probabilities and shorter link-length scales.
As we saw, this behaviour happens because, when $N+1$ increases beyond a power of $2$, the minimum number of factors of the swap success probability suppressing the end-to-end rate increases by $1$, so the performance of balanced trees drops sharply.
The performance of the optimal stochastic strategy, by contrast, declines more smoothly as $N$ increases.
As we argued above, the number of these factors matters more when $x_{0}$ is small, and when the swap success probability is small, one extra factor of it causes a particularly sharp drop.
Together, these facts explain why the effect is more pronounced at shorter link-length scales and lower swap success probabilities.
\par
\begin{figure}
    \centering
    \includegraphics[width=0.49\textwidth]{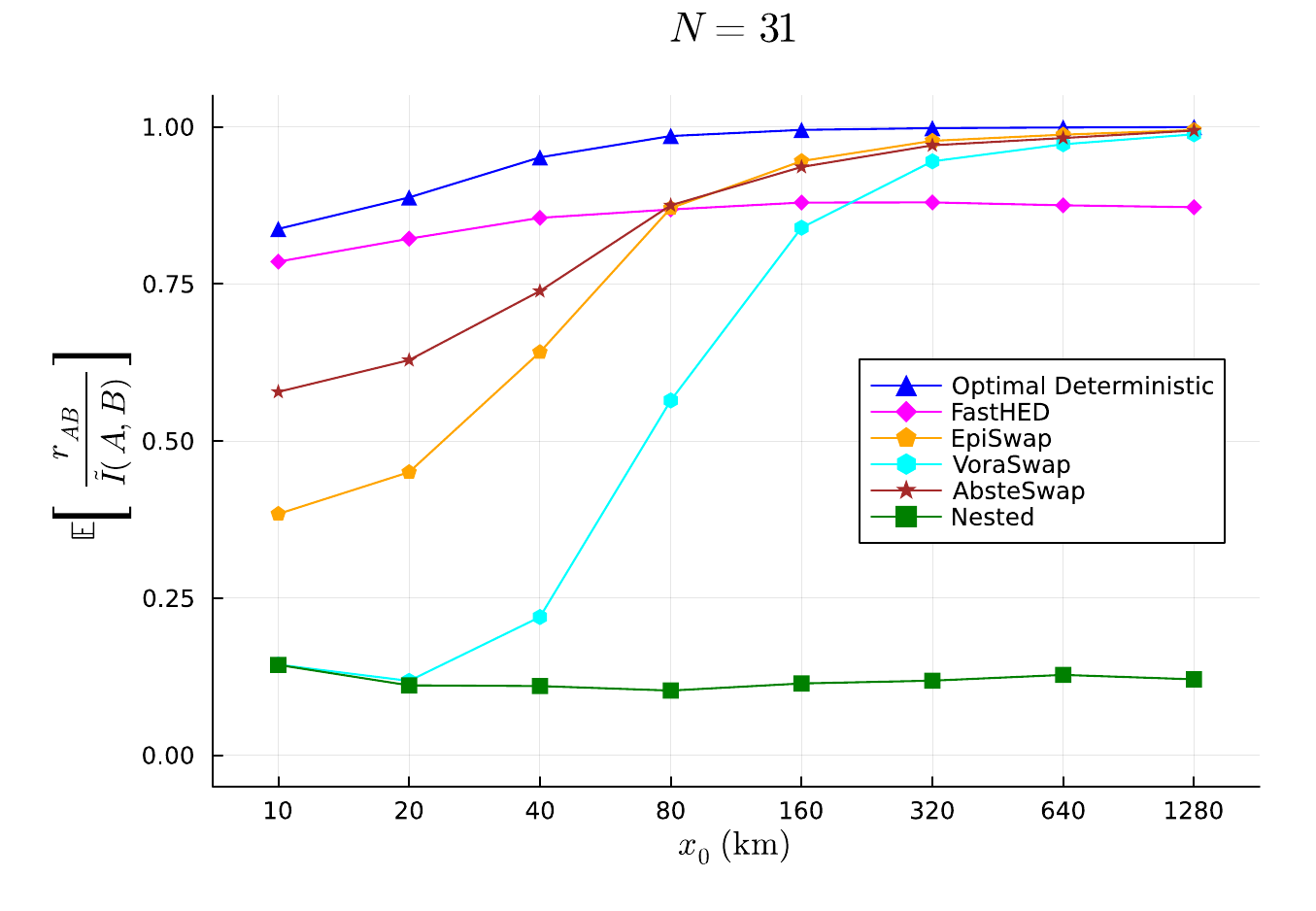}
    \caption{An analogous plot to the middle left-hand panel of Figure~\ref{fig:x0Sweep}, but with each swap success probability drawn independently and uniformly from $\left[0, 1\right]$, $x_{0}$ values taken from $\left\{10\text{km}, 20\text{km}, 40\text{km}, \dots, 1280\text{km}\right\}$ and with EpiSwap and AbsteSwap added. Each point is the mean of the per-chain ratio over $1{,}000$ random chains for each $x_{0}$.}
    \label{fig:RepeaterHeterogeneity}
\end{figure}

We now turn from differences in link rate to differences in swap success probability.
Figure~\ref{fig:RepeaterHeterogeneity} shows results when each repeater’s swap success probability is drawn independently and uniformly from $\left[0, 1\right]$.
At low $x_{0}$, the optimal deterministic strategy and FastHED come fairly close to the optimal stochastic strategy, whereas VoraSwap and nested swapping do considerably worse.
As $x_{0}$ increases, we see transitions like those in Figure~\ref{fig:x0Sweep}, although they appear more gradual.

Unlike nested swapping, which in Figure~\ref{fig:RepeaterHeterogeneity} appears to perform poorly even at low $x_{0}$, FastHED performs similarly to the optimal deterministic strategy, especially when the link rates are relatively homogeneous.
So some fairly balanced trees perform well, but not all.
Even with perfectly homogeneous link rates, this makes sense when the swap success probabilities are heterogeneous.
In that case, with every link rate equal to $r$, the end-to-end rate would be $r$ times the smallest, over all paths from the root to a leaf, of the product of the swap success probabilities along the path.
Unlike nested swapping, FastHED can choose trees that avoid placing too many repeaters with low swap success probabilities on one path.
In general, repeaters with low swap success probabilities are better placed near the leaves, and those with high probabilities near the root, because a repeater near the root lies on many root-to-leaf paths.
\par
VoraSwap’s greedy heuristic sensibly leaves swaps involving scarcer ebits until late in the order, but it loses its effectiveness when heterogeneity in the swap success probabilities matters.
It then tends to schedule swaps at repeaters with high success probabilities early, sometimes even at the expense of scarce entanglement.
For this reason, when swap success probabilities are heterogeneous, we propose the following generalization of VoraSwap.
\par
Given $\alpha \in \mathbb{R}$, rather than choosing at each step the repeater that maximizes
\begin{equation}
p\min\left(\left\{r_{L}, r_{R}\right\}\right)\text{,}
\end{equation}
the generalized protocol always chooses the repeater that maximizes
\begin{equation}
p^{\alpha}\min\left(\left\{r_{L}, r_{R}\right\}\right)\text{.}
\end{equation}
A negative $\alpha$ tends to place repeaters with lower swap success probabilities near the leaves.
Figure~\ref{fig:RepeaterHeterogeneity} includes two instances of this generalized algorithm.
Epicurean swapping (EpiSwap) has $\alpha = 0$: with more refined tastes than VoraSwap, it ignores swap success probabilities altogether.
Abstemious swapping (AbsteSwap) has $\alpha = -1$ and thus resists the temptation to swap early at repeaters with high success probabilities.
The best value of $\alpha$ depends on the chain: the more heterogeneous the link rates are compared with the swap success probabilities, the closer to zero we would expect it to be.

\section{Queueing Times}\label{Queueing}

\subsection{Queueing model}\label{QueueingModel}

Each swap needs two ebits, so the first to arrive must wait for the second.
Meanwhile, the first ebit may interact with the environment, which adds noise and lowers its quality.
Another important way to compare swapping strategies, then, is by how long they make ebits queue in memory.
\par
To compare these queueing times, we propose a simple heuristic: we give each ebit an age, and a pure ebit has age $0$.
While an ebit waits in memory, its age increases by the time spent waiting.
If ebits of ages $a_{1}$ and  $a_{2}$ are swapped successfully, the new ebit is formed with age $a_{1}+a_{2}$.
\par
In Appendix~\ref{Memories}, we show that, if every qubit is stored in an identical memory that depolarizes or dephases at a constant rate, an ebit’s age and its state are in one-to-one correspondence.
We also consider realistic memories which are well approximated, to first order, by dephasing channels with a constant rate.
Our ageing model may not describe other kinds of memory exactly, but age remains a reasonable guide to an ebit’s quality, since in the memories we consider an ebit does not become less noisy the longer it waits.
\par
So far, the only assumption we have made about ebit generation is that, over a long enough period, the number of ebits a link generates is well approximated by its long-run rate.
In this section, for concreteness, we also assume that each pair of neighbouring nodes $X$ and $Y$ generates ebits according to a Poisson point process (PPP) with rate $r_{XY}$, independently of the other links, and that swaps are instantaneous.
\par
At a repeater whose eligible ebits arrive at different long-run rates on its two sides, a queue builds up on the side with the higher rate.
We call this side the queueing side and the other the non-queueing side.
As soon as an eligible ebit arrives on the non-queueing side, the repeater attempts to swap it with one from the queue.
When the two rates are equal, the queue can build up on either side.
If the two inputs arrive according to independent Poisson point processes, as at a swap of two links, the difference between the queue lengths follows a symmetric random walk; in general, it depends on the history of the whole chain (Appendix~\ref{AgeSampling}).
The queues then need not have a stationary state, so rather than assume one, we simulate each chain forwards in time, starting with empty memories, and record the ages of the end-to-end ebits it delivers during a late time window (Appendix~\ref{AgeSampling}).
\par
We also assume that a repeater always takes the most recently produced ebit from its queue (last in, first out).
This is the ebit formed most recently, whether by a link or by a swap, and it need not be the youngest by our measure of age.

\subsection{Results}\label{QueuingResults}

Suppose $X$ and $Y$ are two nodes in the chain and a given strategy sometimes produces $X\text{--}Y$ ebits.
Let $E_{\left\{X, Y\right\}}$ be the age of such an ebit when it is formed.
Algorithm~\ref{alg:SampleAge} in Appendix~\ref{AgeSampling} simulates a chain under a given strategy and records when each end-to-end ebit is delivered and how old it is.
It handles a deterministic strategy as a stochastic strategy in which every choice has probability $1$.
\par
\begin{figure}
    \centering
    \includegraphics[width=0.48\textwidth]{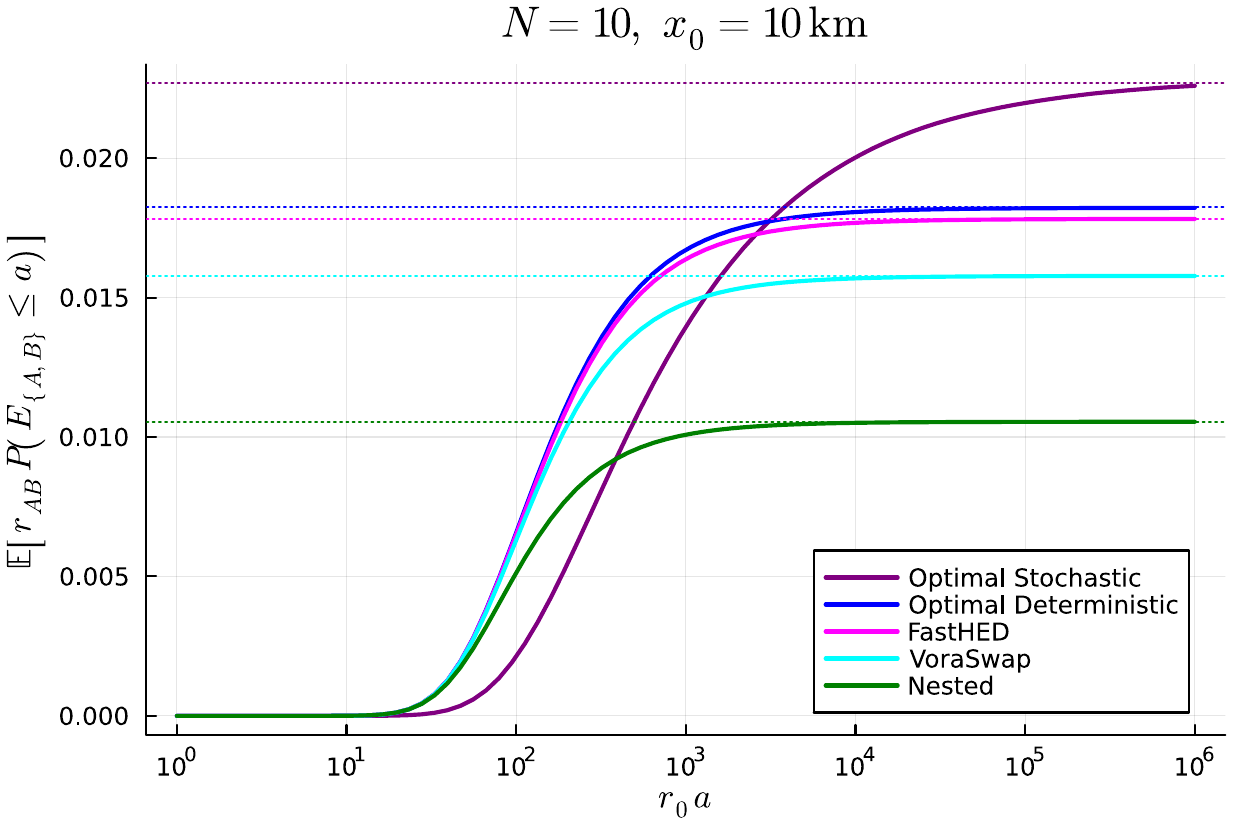}
    \caption{Scaled empirical CDFs of $E_{\left\{A, B\right\}}$ for five swapping strategies on random chains with $N = 10$, $x_{0} = 10\text{km}$ and $p_{1} = p_{2} = \dots = p_{N} = \frac{1}{2}$. The $y$-value at $r_{0}a$ is the mean rate at which a strategy delivers end-to-end ebits no older than $a$. The optimal stochastic strategy is shown in purple, the optimal deterministic strategy in blue, FastHED in magenta, VoraSwap in cyan and nested swapping in green. Dotted lines in the same colours show each strategy's mean end-to-end rate $r_{AB}$, where, for the optimal stochastic strategy, $r_{AB}$ denotes $\tilde{I}\left(A, B\right)$. We generated $1{,}000$ chains. For each chain and strategy, we simulated the chain from empty memories for a time $\frac{10^{6}}{r_{0}}$, then counted the end-to-end ebits of age at most $a$ delivered in a window of length $\frac{3{,}000}{r_{AB}}$, which holds about $3{,}000$ deliveries, and divided by the window's length (Appendix~\ref{AgeSampling}). Each curve is the mean of this rate over the chains. The $x$-axis is scaled logarithmically and stops at $r_{0}a = 10^{6}$.}
    \label{fig:AbsoluteQueueingTime}
\end{figure}

From the ebits delivered in a late time window, we can estimate the cumulative distribution function (CDF) of the ages of the end-to-end ebits that a strategy produces.
Figure~\ref{fig:AbsoluteQueueingTime} shows these CDFs, each scaled by the strategy's delivery rate, so that the $y$-value at a given cut-off age $a$ is the long-run rate at which the strategy delivers end-to-end ebits no older than $a$.
The $x$-axis shows $r_{0}a$, the cut-off age in units of $\frac{1}{r_{0}}$.

\par
As expected, the optimal deterministic strategy performs better than the other deterministic strategies.
The optimal stochastic strategy must perform best as the cut-off age tends to infinity, but at lower cut-off ages it performs worse than the deterministic strategies.
In other words, the optimal stochastic strategy tends to produce older, noisier ebits than the deterministic strategies.
\par
We believe the main reason the optimal stochastic strategy produces such old ebits is the effect described in Appendix~\ref{WaitingTimes}: when eligible ebits arrive at equal rates on the two sides of a repeater, the waiting time has no finite mean, so queueing times are long.
In our model of random heterogeneous chains, this almost never happens with a deterministic strategy.
Indeed, it did not occur for any deterministic strategy on any of the 1,000 chains generated for Figure~\ref{fig:AbsoluteQueueingTime}.
By contrast, the optimal solutions of the linear programme often balance the two input rates of a swap exactly: 917 of the $1{,}000$ optimal stochastic strategies behind Figure~\ref{fig:AbsoluteQueueingTime} contain at least one such swap.
A second reason may be that, under the stochastic strategy, an $X\text{–}Z$ ebit queueing for a partner cannot use just any $Y\text{–}Z$ ebit: it must wait for one earmarked for making an $X\text{–}Y$ ebit.
\par
Now consider the dephasing model of Appendix~\ref{Memories}.
By Equation~\ref{FidelityDecay}, the Bell fidelity of an end-to-end ebit is
\begin{align}
    F\left(E_{\left\{A, B\right\}}\right) &= \frac{1+\exp\left(-\frac{E_{\left\{A, B\right\}}}{\tau}\right)}{2} 
    = \frac{1+\exp\left(-\frac{r_{0}E_{\left\{A, B\right\}}}{r_{0}\tau}\right)}{2}\text{.}
\end{align}
The distillable entanglement of an end-to-end ebit of age $E_{\left\{A, B\right\}}$ is then
\begin{equation}\label{DistillableEntanglement}
    D\left(E_{\left\{A, B\right\}}\right) = 1 + F\log_{2}\left(F\right) + \left(1-F\right)\log_{2}\left(1-F\right)\text{.}
\end{equation}
To compare strategies, we use $r_{AB}\mathbb{E}\left(D\left(E_{\left\{A, B\right\}}\right)\right)$ as a heuristic, where, for the optimal stochastic strategy, $r_{AB}$ denotes $\tilde{I}\left(A, B\right)$, the rate of the particular optimal solution described in Appendix~\ref{StochasticComplexity}.
This heuristic takes into account both the rate at which a strategy produces ebits and their quality. It is idealized: it assumes that the end nodes know the age of each ebit, for example from timing information sent with the swap outcomes, and that they distil ebits of each age separately, in the limit of many copies.
\par
Figures~\ref{fig:NVMemory} to~\ref{fig:AMemory} in Appendix~\ref{SuppFigures} show how this heuristic varies with $N$ for the optimal stochastic strategy, the optimal deterministic strategy, FastHED, VoraSwap and nested swapping, for each platform with the current and possible future parameters of Table~\ref{tab:Memories}.
With current NV centres at $N = 31$, for example, the optimal deterministic strategy delivers about $0.009$MHz of distillable entanglement, against about $0.004$MHz for the optimal stochastic strategy.
Since every link rate is proportional to $r_{0}$, ages measured in units of $\frac{1}{r_{0}}$ are the same for every platform.
By Equation~\ref{FidelityDecay}, the ratio of two strategies' values of the heuristic therefore depends on the memory only through $r_{0}\tau$.
Figure~\ref{fig:Hook} shows this ratio for the two optimal strategies across $N$ and $r_{0}\tau$.
In Section~\ref{Comparison}, the optimal stochastic strategy had the higher rate on every chain, and we averaged the per-chain fractions.
Here, either strategy can come out ahead on a given chain, so we instead take the ratio of the mean rates.
This ratio measures total throughput over many chains, and becomes its reciprocal when the two strategies are exchanged.
For each of the ten parameter sets, Table~\ref{tab:Memories} gives the crossover length $N^{*}$, beyond which the optimal deterministic strategy delivers distillable entanglement faster than the optimal stochastic strategy.
The crossover length grows steadily with $r_{0}\tau$, from $2$ for current quantum dots ($r_{0}\tau = 150$) to $23$ for current atoms ($r_{0}\tau = 125{,}000$).
For four of the five future parameter sets, the optimal stochastic strategy keeps the advantage up to $N = 31$, where the optimal deterministic strategy achieves between about $0.74$ and $0.90$ of its value.
We expect the optimal deterministic strategy to overtake it at larger $N$, for the reason given below, but our simulations do not reach that point.

\begin{table}
    \centering
    \begin{tabular}{llrrrc}
        & & $r_{0}$ (MHz) & $\tau$ (ms) & $r_{0}\tau$ & $N^{*}$ \\
        \hline
        Current & Quantum dots & $100$ & $0.0015$ & $150$ & $2$ \\
                & SiV centres & $1.5$ & $0.5$ & $750$ & $3$ \\
                & Ions & $0.1175$ & $10$ & $1175$ & $3$ \\
                & NV centres & $2.5$ & $5$ & $12500$ & $9$ \\
                & Atoms & $2.5$ & $50$ & $125000$ & $23$ \\
        \hline
        Future  & Quantum dots & $600$ & $0.15$ & $90000$ & $20$ \\
                & Ions & $5$ & $150$ & $750000$ & $>31$ \\
                & Atoms & $7$ & $500$ & $3500000$ & $>31$ \\
                & SiV centres & $250$ & $50$ & $12500000$ & $>31$ \\
                & NV centres & $125$ & $5000$ & $625000000$ & $>31$ \\
    \end{tabular}
    \caption{Currently achievable and possible future values of $r_{0}$ and $\tau$ for different quantum memory platforms~\cite{RealisticMemories}, ordered by $r_{0}\tau$ within each group. $N^{*}$ is the crossover length: the smallest $N \geq 2$ such that the optimal deterministic strategy delivers distillable entanglement faster than the optimal stochastic strategy for every value of $N$ from $N^{*}$ to $31$. We compare mean rates over $1{,}000$ random chains for each $N$, extrapolated to long times (Appendix~\ref{AgeSampling}, which also gives their statistical uncertainty), with $x_{0} = 10\text{km}$ and $p_{1} = \dots = p_{N} = \frac{1}{2}$.}
    \label{tab:Memories}
\end{table}

\par
This is to be expected.
As we have seen, the optimal stochastic strategy makes ebits queue in memory for longer.
The better the memory, the longer an ebit can wait without serious degradation.
However, when $N$ is large, ebits must queue at many repeaters, which magnifies the stochastic strategy’s disadvantage.
\par
If the end nodes did not know the ages, they would hold a mixture with fidelity $\mathbb{E}\left(F\right)$, whose distillable entanglement is $1 + \mathbb{E}\left(F\right)\log_{2}\left(\mathbb{E}\left(F\right)\right) + \left(1-\mathbb{E}\left(F\right)\right)\log_{2}\left(1-\mathbb{E}\left(F\right)\right)$. Because Equation~\ref{DistillableEntanglement} is convex in $F$, this is never larger than $\mathbb{E}\left(D\left(E_{\left\{A, B\right\}}\right)\right)$. We have not computed how this would change the comparison between strategies.
Finite numbers of pairs would also reduce the yield below that of Equation~\ref{DistillableEntanglement}.

\section{Conclusion}

Although the optimal stochastic strategy of Dai et al.~\cite{OptimalStochastic} achieves the highest end-to-end rate, it faces at least two practical obstacles.
First, it can be computationally expensive to find.
Second, it forces ebits to queue in memory for long periods.
Indeed, in our simulations it often formed critical queues (with equal arrival and service rates), whose mean waiting time is infinite.
Small changes to the optimal stochastic strategy could give its queueing times a finite mean but, by Equation~\ref{MeanQueue}, they would still be long, because the service and arrival rates would remain similar.
\par
The optimal deterministic strategy is a more practical alternative.
Its end-to-end rate is consistently a large fraction of the optimal stochastic rate (about $70\%$ at $N = 63$, with $x_{0} = 10\text{km}$ and $p = \frac{1}{2}$) and sometimes almost equal to it.
With FastOpt, our $N^{2}$-time algorithm, finding the optimal deterministic strategy on long chains takes far less time than finding the optimal stochastic strategy with standard linear-programming solvers.
Furthermore, because the optimal deterministic strategy makes ebits queue for much shorter times, our modelling suggests that, with currently available memories, it distributes end-to-end distillable entanglement faster than the optimal stochastic strategy, averaged over random chains, beyond a crossover chain length.
This length grows with the memory's $r_{0}\tau$, from about $2$ repeaters for quantum dots to about $23$ for atoms (Table~\ref{tab:Memories}).
\par
On very long chains, even finding the optimal deterministic strategy may become impractical.
None of the heuristic strategies consistently matches the optimal deterministic strategy, but each comes close in suitable conditions.
Typically, FastHED does well when link rates are relatively homogeneous, whereas VoraSwap does well when they are highly heterogeneous. In our tests with heterogeneous swap success probabilities (Figure~\ref{fig:RepeaterHeterogeneity}), our variants of VoraSwap improved on it.
\par
This work could be extended in several directions.
We have relied on idealized assumptions, and it would be interesting to study swapping strategies under more realistic ones.
Another avenue would be to apply these methods to general quantum networks, not just repeater chains.
Finally, a natural question is how to find swapping strategies, stochastic or deterministic, that maximize $r_{AB}\mathbb{E}\left(D\left(E_{\left\{A,B\right\}}\right)\right)$.

\bigskip

\noindent \textbf{Acknowledgements.}~This work was supported by UK Research and Innovation (UKRI) through the Integrated Quantum Networks Research Hub (IQN, EP/Z533208/1).
Gemini 3.5 Flash and Claude Opus 5.5 generated the pseudocode for the algorithms.
Claude Opus 5.5 also helped to revise the text and to write the simulation and plotting code.
We directed and checked all of this work, and take full responsibility for the paper.


\appendix

\section{Counting the swapping trees}\label{TreeCombinatorics}

For every $n \in \mathbb{N}$, let $S_{n}$ denote the number of possible swapping trees on a chain with $n$ intermediate repeaters.
If $N = 0$, the only possible swapping tree is the empty tree, so $S_{0} = 1$.
If $N \geq 1$, the tree has a root, $R_{k_{AB}}$, and is determined by the root's descendant trees.
Summing over the $N$ possible roots gives,
\begin{equation}
    S_{N} = \sum_{k=1}^{N}{S_{k-1}S_{N-k}}\text{.}
\end{equation}
\par
The solution to this recurrence relation is given by the Catalan numbers \cite{Stanley_2015}:
\begin{equation}
    S_{N} = C_{N}\text{.}
\end{equation}
As $N \to \infty$,
\begin{equation}
    C_{N} \sim \frac{4^{N}}{N^{\frac{3}{2}}\sqrt{\pi}}\text{.}
\end{equation}
This exponential growth soon makes a brute-force search infeasible, hence the need for dynamic programming (Algorithm~\ref{alg:OptimalSwapping} and FastOpt, Algorithm~\ref{alg:ComputeOptimalDP}).

\section{The optimal stochastic strategy}\label{StochasticComplexity}

\subsection{The technique}

Dai et al.~\cite{OptimalStochastic} show how to find the optimal strategy when the swapping tree may differ from one end-to-end ebit to the next.
Their method applies to general quantum networks, but we focus on repeater chains.
It solves a linear programme whose optimum is the highest end-to-end rate that entanglement swapping can achieve under our assumptions.
In general, no single fixed tree achieves this rate.
Instead, the solution effectively gives an optimal probability distribution over swapping trees, and each end-to-end ebit is produced by a tree drawn at random.
We describe only the linear programme; Dai et al.~\cite{OptimalStochastic} explain why its solution yields the optimal end-to-end rate.
\par
Let $E$ be the set of unordered pairs of nodes.
The linear programme's variables are $f_{\left\{X, Y\right\}}^{\left\{X, Z\right\}} \in \mathbb{R}$ and $u_{\left\{X, Y\right\}} \in \mathbb{R}$, for every $\left(\left\{X, Z\right\}, \left\{X, Y\right\}\right)$ in $E^{2}$.
For every $\left(X, Y, Z\right) \in V^{3}$, let
\begin{equation}
    g\left(X, Y, Z\right) = \frac{f_{\left\{X, Y\right\}}^{\left\{X, Z\right\}} + f_{\left\{X, Y\right\}}^{\left\{Y, Z\right\}}}{2}
\end{equation}
For every $\left(X, Y\right) \in V^{2}$, let $r_{XY}' = r_{XY}$ if $X$ and $Y$ are neighbours, and $r_{XY}' = 0$ otherwise.
Finally, for every $\left(X, Y\right) \in V^{2}$, let
\begin{equation}
    I\left(X, Y\right) = r_{XY}' + \sum_{Z \in V \setminus \left\{X, Y\right\}}p_{m\left(Z\right)}g\left(X, Y, Z\right)\text{.}
\end{equation}
\par
We must then solve a linear programme.
The linear programme is to maximize $I\left(A, B\right)$, subject to four sets of constraints on $f$ and $u$.
First, for every $\left\{X, Y\right\} \in E \setminus\left\{\left\{A, B\right\}\right\}$, $I\left(X, Y\right)$ must be equal to
\begin{equation}
     \left(1 - u_{\left\{X, Y\right\}}\right)r_{XY}' + \sum_{Z \in V \setminus\left\{X, Y\right\}}h\left(X, Y, Z\right)\text{,}\label{InEqualsOut}
\end{equation}
where, for every $Z \in V$,
\begin{equation}
    h\left(X, Y, Z\right) = f_{\left\{X, Z\right\}}^{\left\{X, Y\right\}} + f_{\left\{Y, Z\right\}}^{\left\{X, Y\right\}}\text{.}
\end{equation}
Second, for every $\left(X, Y, Z\right) \in V^{3}$, we must have
\begin{equation}
    f_{\left\{X, Y\right\}}^{\left\{X, Z\right\}} = f_{\left\{X, Y\right\}}^{\left\{Y, Z\right\}} \geq 0\text{.}\label{InputSymmetry}
\end{equation}
Third, for every $X \in V$, we must have
\begin{equation}
    f_{\left\{A, X\right\}}^{\left\{A, B\right\}} = f_{\left\{B, X\right\}}^{\left\{A, B\right\}} = 0\text{.}
\end{equation}
Finally, for every $e \in E$, we must have
\begin{equation}
    u_{e} \in \left[0, 1\right]\text{.}
\end{equation}
\par
We assume that $f$ and $u$ solve this linear programme. The solution need not be unique: different optimal solutions give the same end-to-end rate but can route ebits differently, or discard different amounts of each link's output through $u$, and so can make ebits queue for different lengths of time. Throughout, ``the optimal stochastic strategy'' means the strategy given by the solution that HiGHS returns; another optimal solution could give different ages.
An $X\text{–}Y$ ebit can be used in an attempt to create either an $X\text{–}Z$ ebit or a $Y\text{–}Z$ ebit, for any other node $Z$.
We choose this target at random.
The probability that the ebit is used in a swap intended to produce an $X\text{–}Z$ ebit is
\begin{equation}
    \frac{f_{\left\{X, Z\right\}}^{\left\{X, Y\right\}}}{\sum_{Z' \in V \setminus \left\{X, Y\right\}}h\left(X, Y, Z'\right)}\text{.}
\end{equation}
Likewise, the probability that it is used to produce a $Y\text{–}Z$ ebit is
\begin{equation}
    \frac{f_{\left\{Y, Z\right\}}^{\left\{X, Y\right\}}}{\sum_{Z' \in V \setminus \left\{X, Y\right\}}h\left(X, Y, Z'\right)}\text{.}
\end{equation}
Each ebit's target is chosen independently.
Without loss of generality, we assume that $f_{\left\{X, Y\right\}}^{\left\{X, Z\right\}} = f_{\left\{X, Y\right\}}^{\left\{Y, Z\right\}} = 0$ unless $Z$ lies between $X$ and $Y$, so every sum over swaps runs only over repeaters $Z$ strictly between the relevant nodes and $p_{m\left(Z\right)}$ is always defined. Where a denominator below is zero, the corresponding allocation has zero flow and we take it to be zero.
\par
Given $\left(X, Y\right) \in V^{2}$, let $\tilde{I}\left(X, Y\right)$ be the long-run rate at which this strategy produces $X\text{--}Y$ ebits.
Now, given $Z \in V \setminus \left\{X, Y\right\}$, the rate at which ebits shared between $X$ and $Z$ are allocated to being used to produce ebits shared between $X$ and $Y$ is
\begin{equation}
    \lambda_{\left\{X, Y\right\}}^{\left\{X, Z\right\}} = \frac{\tilde{I}\left(X, Z\right)f_{\left\{X, Y\right\}}^{\left\{X, Z\right\}}}{\sum_{Z' \in V \setminus \left\{X, Z\right\}}h\left(X, Z, Z'\right)}\text{.}
\end{equation}
Then $\tilde{I}\left(X, Y\right)$ equals
\begin{align}
     &r_{XY}' + \sum_{Z \in V \setminus \left\{X, Y\right\}}{\min\left(\left\{\lambda_{\left\{X, Y\right\}}^{\left\{X, Z\right\}}, \lambda_{\left\{X, Y\right\}}^{\left\{Y, Z\right\}}\right\}\right)p_{m\left(Z\right)}} \nonumber \\
     \geq &I\left(X, Y\right)\text{.}
\end{align}
The optimal stochastic strategy therefore produces $A\text{–}B$ ebits at a long-run rate of
\begin{equation}
    \tilde{I}\left(A, B\right) = I\left(A, B\right)\text{.}
\end{equation}

\subsection{The computational complexity of solving the linear programme}

The time needed to solve this linear programme depends on the algorithm used.
We first analyse the theoretical time complexity of the best-known interior-point methods.
Section~\ref{OptimalDeterministic} compares running times empirically.
Both show that, as $N$ increases, finding the optimal stochastic strategy with the method of Dai et al.~\cite{OptimalStochastic} becomes impractical much sooner than finding the optimal deterministic strategy with FastOpt.
\par
The best-known interior point algorithms need $\mathcal{O}\left(K^{\frac{1}{2}}\right)$ iterations, where $K$ is the number of variables to be optimized \cite{doi:10.1137/1.9781611971453}.
Each iteration solves a linear system, which Cholesky decomposition does in $\mathcal{O}\left(K^{3}\right)$ time in the worst case.
In practice, the problem’s sparsity usually makes each iteration faster; an optimistic estimate is of order $K^{2}$ per iteration.
Overall, this gives an optimistic estimate of order $K^{\frac{5}{2}}$ and a conservative one of order $K^{\frac{7}{2}}$, each multiplied by a logarithmic factor that depends on the accuracy required. These are rough estimates rather than bounds: the true cost depends on the formulation, the solver and the sparsity of the linear systems it solves.
There are $\Theta\left(N^{3}\right)$ variables in $f$ and $\Theta\left(N^{2}\right)$ in $u$.
Our optimistic estimate is therefore of order $N^{\frac{15}{2}}$ and our conservative one of order $N^{\frac{21}{2}}$.
Both compare unfavourably with the $\Theta\left(N^{2}\right)$ running time of FastOpt (Algorithm~\ref{alg:ComputeOptimalDP}).
\par
Our timings in Figure~\ref{fig:runtimePlot} (Section~\ref{OptimalDeterministic}) used the simplex method rather than an interior-point method, so they test this estimate only loosely; the fitted gradient for the optimal stochastic strategy, $7.074$, lies slightly below our optimistic estimate.

\section{Ebit ageing and quantum memories}\label{Memories}

In Section~\ref{QueueingModel}, we introduced an ebit’s age as a heuristic for how noisy it is. 
Two important models of quantum noise are described exactly by this heuristic, in the sense that an ebit’s age is in one-to-one correspondence with its density operator.
\par
The first is the depolarizing model, a common pessimistic model of noise.
In this model, an ebit is either unaffected by noise or completely depolarized, in which case its density operator is maximally mixed.
The time until depolarization is exponentially distributed, and a depolarized ebit is lost for good.
To track a noisy ebit’s density operator, we need only the probability that it has been depolarized; its age, which tells us how long it has been at risk of depolarization, gives this probability.
\par
If ebits of ages $a_{1}$ and $a_{2}$ are swapped successfully, the resulting ebit will be depolarized if and only if at least one of them was.
The probability that at least one was depolarized equals the probability that a single ebit is depolarized during time $a_{1}+a_{2}$ in memory.
The correct age of the resulting ebit is therefore $a_{1}+a_{2}$, as in our model.
\par
The second model is the dephasing model.
In this model, phase flips hit each of the ebit’s two qubits according to independent Poisson point processes, one per qubit.
An even total number of such phase flips applied to a Bell state $\Ket{\Phi_{I}}$ leaves it unaffected, whereas an odd total turns it into an orthogonal Bell state $\Ket{\Phi_{Z}}$.
Again, the ebit’s age gives the probability that the total number of phase flips while it was in memory is odd.
\par
Now suppose we successfully swap two such ebits, of ages $a_{1}$ and $a_{2}$.
If both ebits were in the same Bell state, the result will be $\Ket{\Phi_{I}}$; if one was in $\Ket{\Phi_{I}}$ and the other in $\Ket{\Phi_{Z}}$, the result will be $\Ket{\Phi_{Z}}$.
In other words, the result will be $\Ket{\Phi_{I}}$ if the total number of phase flips on all four qubits was even and $\Ket{\Phi_{Z}}$ otherwise.
The probability of an odd total equals the probability that a single ebit suffers an odd number of phase flips during time $a_{1}+a_{2}$ in memory.
Therefore, the age of an ebit resulting from a successful swap of this kind is $a_{1}+a_{2}$, as required.
\par
The dephasing model is particularly useful because it closely approximates the true evolution of many realistic spin-based and atom-based quantum memories.
Under this model, the fidelity of an ebit of age $a$ with $\Ket{\Phi_{I}}\Bra{\Phi_{I}}$ is
\begin{equation}\label{FidelityDecay}
    F\left(a\right) = \frac{1 + \exp\left(-\frac{a}{\tau}\right)}{2}\text{,}
\end{equation}
where $\tau$ is the memory's dephasing time.
Van Loock et al.~\cite{RealisticMemories} give current and possible future values of $r_{0}$ and $\tau$ for quantum memories based on nitrogen-vacancy (NV) centres, silicon-vacancy (SiV) centres, quantum dots, calcium and ytterbium ions, and rubidium atoms.
Table~\ref{tab:Memories} lists these values.

\section{Simulating the ages of end-to-end ebits}\label{AgeSampling}

\subsection{The simulation}\label{ForwardSimulation}
Algorithm~\ref{alg:SampleAge} simulates a fixed chain under a fixed swapping strategy.
Each link $\ell$ generates ebits according to its own Poisson point process with rate $r_{\ell}$, and the memories start empty.
Throughout this appendix, we measure time in units of $\frac{1}{r_{0}}$.
\par
We call each way of combining an $X\text{--}R_{k}$ ebit and an $R_{k}\text{--}Y$ ebit into an $X\text{--}Y$ ebit a swap type, written $\left(X, R_{k}, Y\right)$.
Each swap type has two stacks of unlimited capacity, one for each of its inputs.
When a new ebit forms, it is assigned to one of the swap types that consume it, chosen at random with probability proportional to that swap type's flow in the solution of Appendix~\ref{StochasticComplexity}.
A deterministic tree has exactly one such swap type for each pair it produces, other than the end-to-end pair.
An ebit for which the strategy has no use is discarded.
\par
If the stack for the other input of its swap type is empty, the new ebit is pushed onto its own stack.
Otherwise, the repeater takes the most recently formed ebit from the other stack (last in, first out) and attempts the swap.
Both ebits are consumed whether or not the swap succeeds.
If it succeeds, the new ebit is handled in the same way straight away, so a single link-level event can set off several swaps.
Each stack entry records when its ebit formed and how old the ebit was at that time.
If an ebit of age $a$ arrives at time $t$ and is swapped with an ebit that formed at time $u$ with age $b$, the new ebit has age $a+b+\left(t-u\right)$, since the second ebit has waited for a time $t-u$.
\newcommand{\ForwardAgeAlgorithm}{%
\begin{algorithm*}
\caption{Simulate a chain from empty memories to the end of the measurement window.}\label{alg:SampleAge}
\begin{algorithmic}[1]
\State Set $t\gets 0$ and $R\gets\sum_\ell r_\ell$, and empty every stack.
\While{$R>0$}
    \State Increase $t$ by an exponentially distributed time with rate $R$.
    \If{$t\ge B+W$} \State \textbf{break} \EndIf
    \State Choose a link $\ell$ with probability $\frac{r_\ell}{R}$.
    \State Let the current ebit be a new ebit across $\ell$, with age $a\gets 0$.
    \Loop
        \If{the current ebit is end-to-end}
            \If{$t\ge B$} \State Record the delivery time $t$ and age $a$. \EndIf
            \State \textbf{break}
        \EndIf
        \If{the strategy has no use for the current ebit} \State \textbf{break} \EndIf
        \State Choose the swap type $q=\left(X, R_{k}, Y\right)$ that will consume the current ebit, and note which input of $q$ it is.
        \If{the stack for the other input of $q$ is empty}
            \State Push $(t,a)$ onto the stack for this input and \textbf{break}.
        \EndIf
        \State Pop the most recent entry $(u,b)$ from the other stack.
        \If{the swap fails, which happens with probability $1-p_k$} \State \textbf{break} \EndIf
        \State Let the current ebit be the new $X\text{--}Y$ ebit, with age $a\gets a+b+t-u$.
    \EndLoop
\EndWhile
\end{algorithmic}
\end{algorithm*}}
\par
Let $t_{d}$ and $a_{d}$ be the time and age of the $d$th end-to-end delivery.
For a bounded function $g$ of age, we estimate the rate at which the strategy delivers $g$ by
\begin{equation}
  \widehat y_g(B,W)=\frac1W\sum_{B\le t_d<B+W}g(a_d)\text{,}
\end{equation}
the total of $g$ over the deliveries in the window $\left[B, B+W\right)$, divided by the window's length.
With $g=1$, this is the raw delivery rate.
With $g(a)=\mathbf{1}_{\{a\le x\}}$, it is the rate of deliveries no older than $x$.
With $g(a)=D(a)$, the distillable entanglement of Equation~\ref{DistillableEntanglement} with the fidelity of Equation~\ref{FidelityDecay}, it is the rate at which the strategy delivers distillable entanglement.
Multiplying by $r_{0}$ converts these estimates to physical units.
\par
We use $B = 10^{6}$ and $W = \frac{3{,}000}{\rho}$, where $\rho$ is the strategy's end-to-end rate in units of $r_{0}$, so that a window holds about $3{,}000$ deliveries.
Since $W$ is fixed in advance, the number of deliveries in the window is random, and an empty window counts as zero.
For Figures~\ref{fig:Hook} and~\ref{fig:NVMemory} to~\ref{fig:AMemory} and Table~\ref{tab:Memories}, we continue each simulation and also record a second window, $\left[4B, 4B+W\right)$, without emptying the stacks in between.
We evaluate every set of memory parameters on the same deliveries.
We average the rates over chains, giving each chain the same weight, and ratios between strategies are ratios of these means.
We estimate statistical uncertainties from the variation between independently generated chains, keeping the strategies on each chain paired.
Successive deliveries in one simulation can be correlated, because different routes through the chain share link-level events.

\subsection{Waiting time at a single swap}\label{WaitingTimes}
Consider a repeater at which eligible ebits arrive on its two sides according to independent Poisson point processes, with rate $r_{S}$ on the queueing side and $r_{A}$ on the non-queueing side, where $r_{S} > r_{A}$, and suppose that a long queue has built up on the queueing side.
When an eligible ebit arrives on the non-queueing side at time $t$, it is paired with the queueing-side ebit formed at the latest time $\tilde{T} < t$ such that strictly more queueing-side than non-queueing-side ebits were formed between $\tilde{T}$ and $t$ (last in, first out).
A reversed Poisson point process is itself a Poisson point process with the same rate, so the waiting time $T = t - \tilde{T}$ of the consumed queueing-side ebit has the same distribution as the busy period of an M/M/1 queue with service rate $r_{S}$ and arrival rate $r_{A}$~\cite{Gross_Shortle_Thompson_Harris_2013}.
For any $s \in \left(0, \infty\right)$, its probability density at $s$ is
\begin{equation}
    \frac{\sqrt{r_{S}r_{A}}I_{1}\left(2\sqrt{r_{S}r_{A}}s\right)}{r_{A}\exp\left(\left(r_{S}+r_{A}\right)s\right)s}\text{,}
\end{equation}
where $I_{1}$ is the modified Bessel function of the first kind and first order.
We then have
\begin{equation}\label{MeanQueue}
    \mathbb{E}\left(T\right) = \frac{1}{r_{S} - r_{A}},~ \text{Var}\left(T\right) = \frac{r_{S} + r_{A}}{\left(r_{S} - r_{A}\right)^{3}}\text{.}
\end{equation}
When $r_{S} = r_{A}$, the same construction gives the first-passage time of a symmetric random walk, which is finite almost surely but has no finite mean: its density decays as $s^{-3/2}$.
In a chain, the waiting times at different repeaters are driven by the same link-level events, so they are not independent.
This is why we simulate whole chains rather than combining results for single swaps.

\subsection{Why the late-time limit exists}
For a finite chain, the ages of late deliveries have a limiting distribution even when the stack lengths do not.
The relevant distribution weights each history by its number of deliveries.
More precisely, fix a chain with a positive end-to-end rate and a time window, and shift the window to time $t$.
The expected number of deliveries in the shifted window with ages in a given set, divided by the expected total number of deliveries in it, converges as $t\to\infty$.
We assume that the links generate ebits according to independent Poisson point processes, that the routing choices and swap outcomes are independent random marks, that swaps are instantaneous, and that the strategy is finite, with every swap producing an ebit that spans more of the chain than either of its inputs.
\par
Start with the long-run rates.
For a swap type $q$, let $L_q(t)$ and $R_q(t)$ be the numbers of ebits assigned to its left and right inputs by time $t$.
Starting from empty stacks, $L_q(t)-R_q(t)$ ebits are waiting on the left (or $R_q(t)-L_q(t)$ on the right), and $q$ has been attempted $\min\left(L_q(t),R_q(t)\right)$ times.
Applying the law of large numbers to the link-level counts, the routing choices and the swap outcomes, working from short spans to long ones, gives the long-run rate of every input and of every pair produced.
At a swap whose inputs arrive at different rates, the queue eventually stays on the side with the higher rate.
\par
At a swap whose inputs arrive at the same rate, the queue keeps changing sides, so we need the joint behaviour of the queues' sides.
Subtract from each count its long-run rate times $t$, and divide by $\sqrt t$.
The scaled link-level counts converge jointly to independent Gaussian variables.
Routing choices and swap outcomes are independent marks applied to $K(t)=ct+O_{\mathrm P}(\sqrt t)$ items.
By the maximal inequality for centred partial sums, their fluctuation can be evaluated at $\lfloor ct\rfloor$ items with an error of $o_{\mathrm P}(\sqrt t)$, so they add Gaussian fluctuations of their own, with the correlations between the outcomes of a routing choice retained.
Where a minimum is taken of two counts with different rates, the fluctuation of the count with the smaller rate passes through; at a tie, the minimum of the two fluctuations passes through.
By induction on span, the scaled counts converge jointly to a continuous, piecewise-linear function of these Gaussian variables.
\par
For each equal-rate swap that the strategy uses, the limit of its scaled stack difference is zero with probability zero.
To see this, shift the Gaussian variables of the links spanned by its left input by $c$ times their own rates, keeping all the other variables fixed.
Every scaled count over that span then shifts by $c$ times its own long-run rate, including through tied minima, routing choices and swap outcomes.
The right input spans different links and is unaffected, so the scaled difference shifts by $c$ times the positive long-run rate of the left input.
The Gaussian variables of the links are independent of the fluctuations from the routing choices and swap outcomes, and, conditional on those fluctuations, have a joint density.
Integrating along this direction therefore shows that the difference is zero with probability zero.
We condition in this way because the fluctuations of a routing choice can have a singular covariance.
Consequently, the sides of the queues have a joint limiting distribution and, for any fixed $K$, the probability that some queue changes side during an interval of length $K$ at late times tends to zero.
This uses the fact that only finitely many link-level events occur in such an interval, and each can affect a given swap at most once.
\par
Now fix the sides of the queues at the start of a recent interval.
Future link-level events, routing choices and swap outcomes are independent of these sides.
While the sides stay fixed, a swap is attempted exactly when an ebit arrives on the side opposite its queue, and succeeds independently with probability $p_{k}$, so each link-level event traces a single route through the strategy.
Conditional on the sides, the arrivals at any one input therefore form a thinned superposition of the links' Poisson processes.
The two inputs of a swap span disjoint sets of links, so they are independent, although the inputs of different swaps can share events.
For every possible assignment of sides, each output has the long-run rate found above, since at a tie both sides have the same rate.
\par
Extend these marked processes to all times, past and future, with the sides held fixed.
For an arrival that triggers a swap, search backwards in time until the earlier arrivals on the queueing side outnumber those on the triggering side by one.
The arrival found is the formation of its LIFO partner.
This search ends almost surely, because of positive drift or, at equal rates, recurrence, and it can be applied to every event.
Each ebit in the ancestry of a delivery spans less of the chain than the ebit it helps to form, so the ancestry has finite depth, and the finitely many searches it needs all end a finite time in the past almost surely.
For a fixed observation window, cut off every search at a lookback of $K$.
If we first move the window to late times, the sides freeze over any fixed lookback and observation interval; if we then let $K$ grow, the probability that some ancestry is unresolved tends to zero in the limiting construction.
The number of deliveries in the window is at most the number of link-level events in it, which has a finite second moment.
Hence the expected bounded age-marked counts converge, and so does the delivery-weighted distribution of ages.

\subsection{The effect of starting from empty memories}
A single swap shows how starting from empty memories affects the results.
Suppose that its two inputs arrive according to independent Poisson point processes with rate $r$ and that it always succeeds.
Let $f$ be the probability density of the time it takes the difference between the two counts to go from zero to one for the first time, and let $p_0(s)$ be the probability that the two counts, started at time zero, are equal at time $s$.
An ebit that arrives on a given side at time $s$ joins the stack on that side with probability $\frac{1+p_0(s)}{2}$.
Its LIFO waiting time then has density $f$, because it depends only on later, independent arrivals.
Adding the contributions of the two sides, the expected rate of deliveries at time $t$ with ages between $u$ and $u+du$ is
\begin{equation}
  r f(u)\,[1+p_0(t-u)]\,\mathbf{1}_{\{0<u<t\}}\,du\text{,}
\end{equation}
where $p_0(s)=\exp(-2rs)I_0(2rs)$ and $I_0$ is the modified Bessel function of the first kind and zeroth order.
As $t\to\infty$, this tends to $r f(u)\,du$.
Starting from empty memories therefore has two effects: it removes very old deliveries, and it increases the rate of deliveries at every younger age.
So a bound on the number of missing old deliveries does not bound the error.
\par
We assess this effect by comparing the windows beginning at $B$ and $4B$ in the same simulations.
For the four deterministic strategies, the two windows agree to within $0.6\%$ for every memory and every $N$.
For the optimal stochastic strategy, the later window gives distillable-entanglement rates that are typically $1$--$2\%$ lower at $N = 31$, and up to about $5\%$ lower in the noisiest cases, as the excess of young deliveries described above would suggest.
This difference shows how sensitive the results are to the starting time, but it does not by itself bound the remaining error.
\par
In the single-swap example, the excess is proportional to $p_{0}(t-u)$, which decays as $\left(4\pi r t\right)^{-1/2}$ for large $t$.
We therefore assume that the estimate from a window beginning at $b$ has the form $\widehat y_g(b,W) \approx y_{g}^{\infty} + c\,\gamma(b)$, where $\gamma(b) = \frac{1}{W}\int_{b}^{b+W}t^{-1/2}\,dt = \frac{2}{\sqrt{b+W}+\sqrt{b}}$ is the mean of $t^{-1/2}$ over the window and $c$ depends on the chain, the strategy and $g$.
This form is a modelling assumption, supported by the four-window test below; the argument above shows only that the limit exists.
Solving for $y_{g}^{\infty}$ using the two windows of each chain gives
\begin{align}
    y_{g}^{\infty} &= \widehat y_g(B,W) - \kappa\left(\widehat y_g(4B,W) - \widehat y_g(B,W)\right)\text{,} \nonumber \\
    \kappa &= \frac{\gamma(B)}{\gamma(4B)-\gamma(B)}\text{.}
\end{align}
When $W \ll B$, this is approximately $2\widehat y_g(4B,W) - \widehat y_g(B,W)$.
Figures~\ref{fig:Hook} and~\ref{fig:NVMemory} to~\ref{fig:AMemory} and Table~\ref{tab:Memories} use these extrapolated values, averaged over chains with equal weights.
For the raw delivery rate of the optimal stochastic strategy, the extrapolation recovers the planned rate $\tilde{I}\left(A,B\right)$ to within the statistical error, whereas the window beginning at $B$ alone falls short of it by up to $\simeq0.9\%$.
\par
To test this form, we took $20$ chains for each $N \in \left\{1, 3, 7, 15, 31\right\}$ and recorded four windows in each simulation, beginning at $5 \times 10^{4}$, $2 \times 10^{5}$, $10^{6}$ and $4 \times 10^{6}$.
For the optimal stochastic strategy, a straight line in $\gamma(b)$ fits all four windows to within about $0.5\%$.
The exception is current quantum dots at $N = 31$, where the stochastic distillable-entanglement rate is about $10^{-7}r_{0}$ and noise dominates the estimates.
Using the extrapolated values rather than those from the window beginning at $B$ changes the crossover lengths in Table~\ref{tab:Memories} by at most two.
To gauge their statistical uncertainty, we computed paired bootstrap $95\%$ intervals for the ratio of the two optimal strategies' mean rates, resampling chains with both windows of each chain kept together ($2{,}000$ resamples).
At every $N$ other than three, the interval lies on the same side of $1$ as the ratio itself.
The exceptions lie just below the crossovers for current SiV centres ($N = 2$, ratio $0.999$, interval $0.995$--$1.004$), current NV centres ($N = 8$, $0.996$, $0.990$--$1.003$) and future quantum dots ($N = 19$, $0.994$, $0.988$--$1.001$), so each of these crossover lengths could be smaller by one.
The other crossover lengths are unaffected.
Figure~\ref{fig:AbsoluteQueueingTime} uses only the window beginning at $B$; at $N = 10$, the windows beginning at $B$ and $4B$ differ by about $0.3\%$ for the optimal stochastic strategy.


\section{Supplementary figures}\label{SuppFigures}

\begin{figure}[h!]
    \vspace{-0.1cm}
    \centering
    \includegraphics[width=0.42\textwidth]{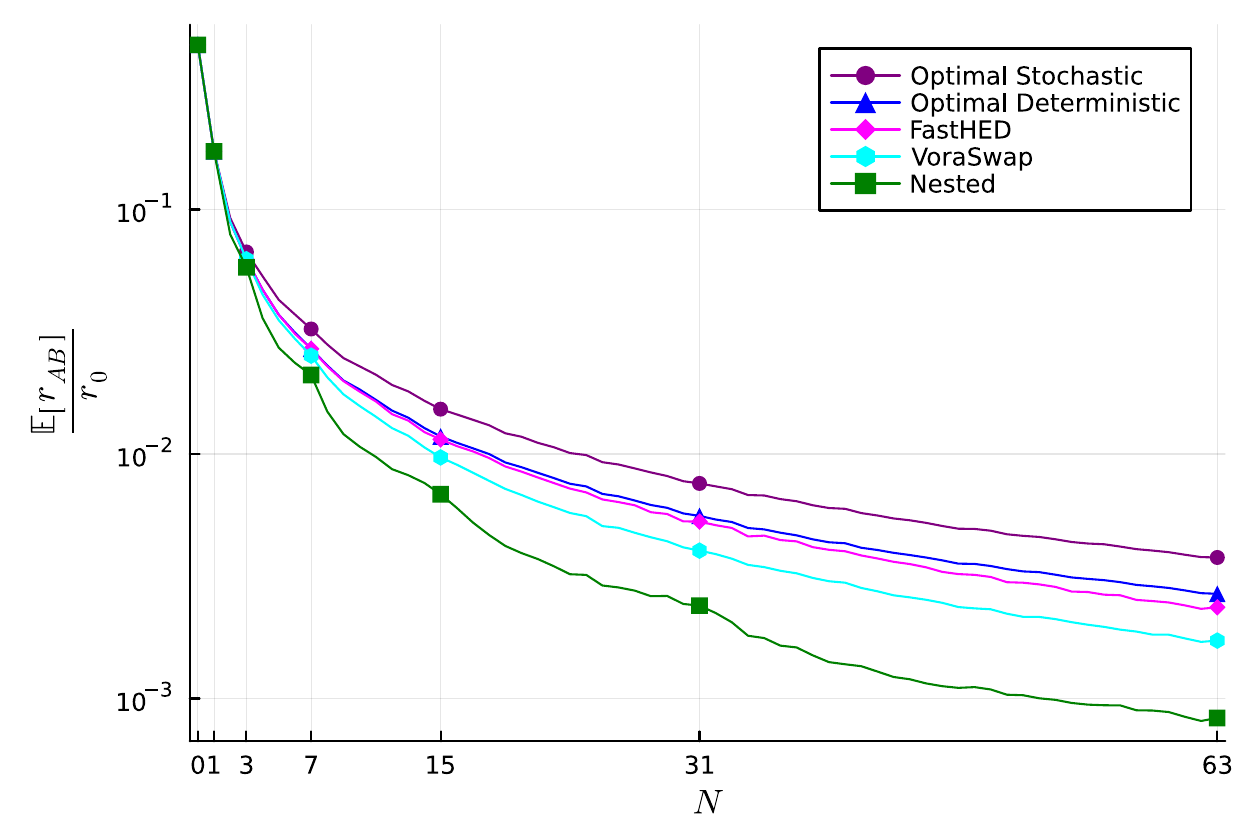}
    \vspace{-0.1cm}
    \caption{The empirical mean of $\frac{r_{AB}}{r_{0}}$ for different swapping strategies on random chains with $N \in \left\{0, 1, 2, \dots, 63\right\}$, $x_{0} = 10\text{km}$ and $p_{1} = \dots = p_{N} = \frac{1}{2}$. For the optimal stochastic strategy, $r_{AB}$ is taken to be $\tilde{I}\left(A, B\right)$, in the notation of Appendix~\ref{StochasticComplexity}. Each point is the mean over $1{,}000$ independently generated chains for that value of $N$. Line segments join neighbouring points, in the colours shown in the legend, and markers show the values at which $N+1$ is a power of $2$. The $y$-axis is scaled logarithmically.}
    \label{fig:absoluteRate}
\end{figure}

\begin{figure*}[t!]
    \centering
    \includegraphics[width=0.95\textwidth]{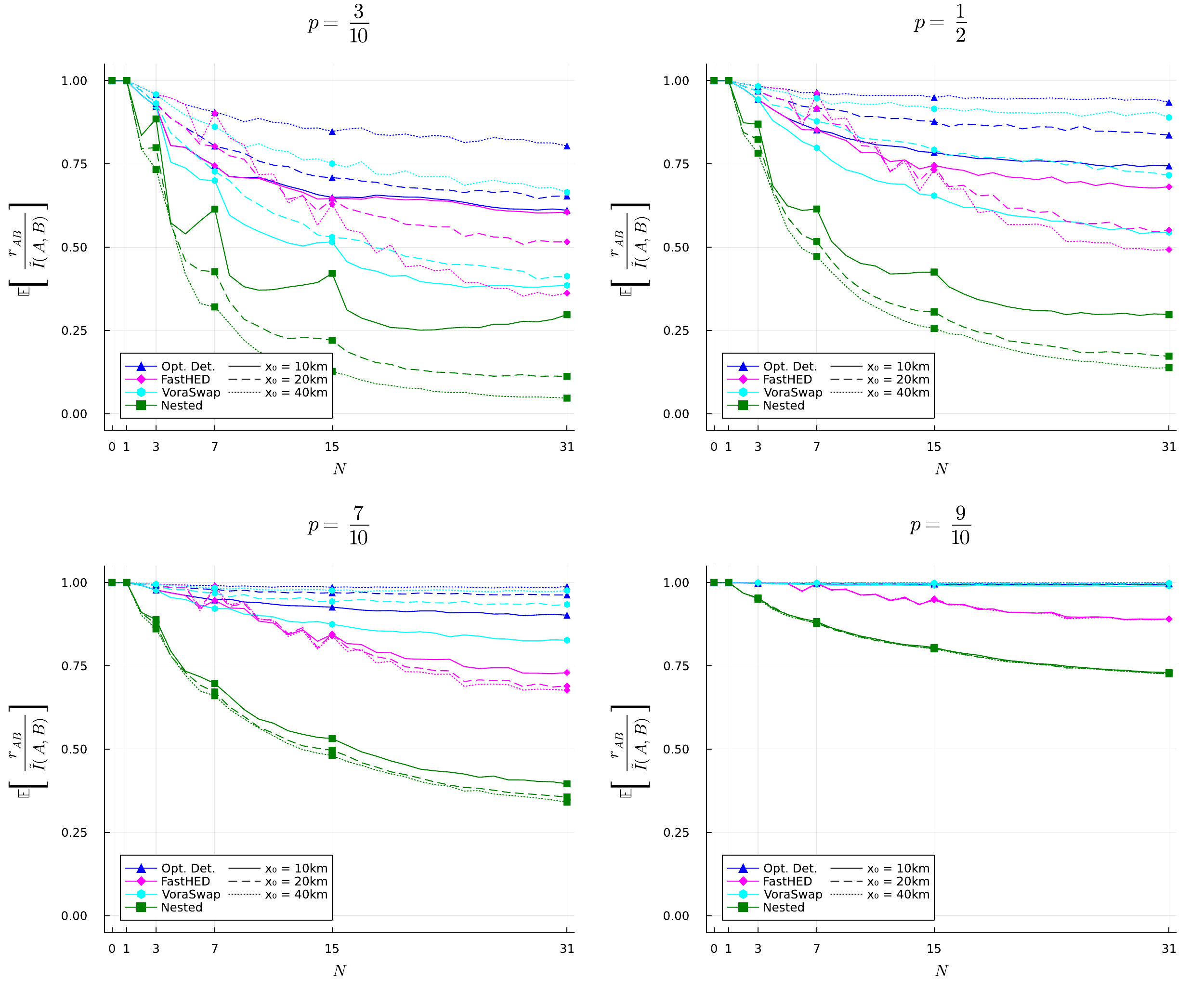}
    \caption{The performance of the optimal deterministic strategy, FastHED, VoraSwap and nested swapping relative to the optimal stochastic strategy, as in Figure~\ref{fig:relativeRate}, for several swap success probabilities and link-length scales. In each panel, we have $p_{1} = p_{2} = \dots = p_{N} = p$ for a different value of $p$, specified in the panel titles. Each point is the mean of the per-chain ratio over $1{,}000$ random chains, generated independently for each combination of $p$, $x_{0}$ and $N$. Lines and markers have been added as in Figure~\ref{fig:absoluteRate}. Line colour shows the strategy (Opt.\ Det.\ denotes the optimal deterministic strategy) and line style shows the link-length scale $x_{0}$, as indicated in the legends.}
    \label{fig:RelativeRatesGrid}
\end{figure*}

\begin{figure*}
    \centering
    \includegraphics[width=0.95\textwidth]{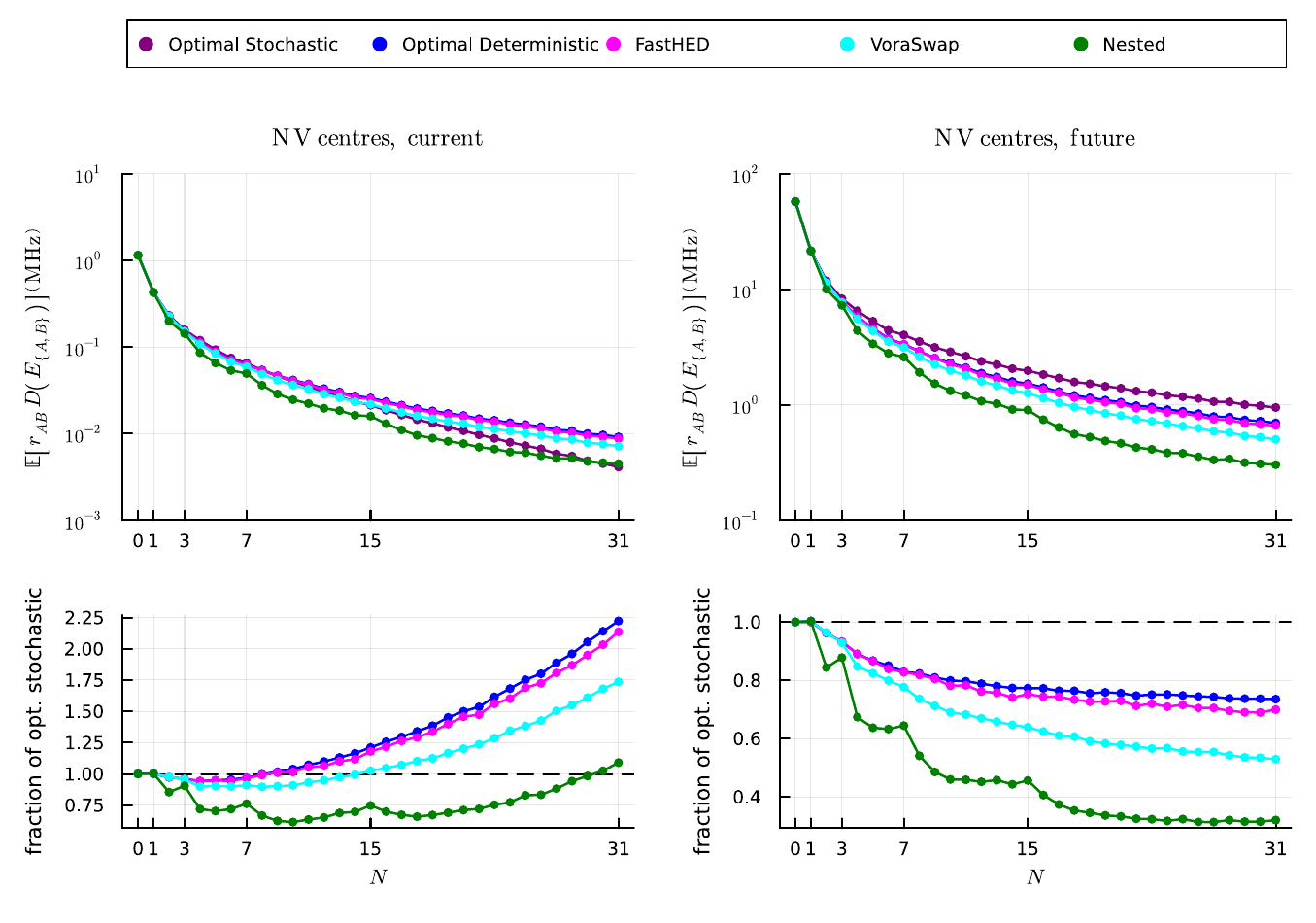}
    \caption{The top row shows, against $N$, the mean rate at which each strategy delivers distillable entanglement, $r_{AB}\mathbb{E}\left(D\left(E_{\left\{A, B\right\}}\right)\right)$, over $1{,}000$ random chains for each $N$. This is the rate at which the strategy would deliver pure end-to-end ebits if noisy ebits were converted into pure ones with a yield equal to their distillable entanglement. The bottom row shows each deterministic strategy's mean as a fraction of the optimal stochastic strategy's mean. The left-hand column uses the current NV-centre parameters of Table~\ref{tab:Memories}, and the right-hand column the possible future ones. We estimated the rates by simulating each chain from empty memories and extrapolating to long times from two late time windows (Appendix~\ref{AgeSampling}), using the same simulations for both columns. Throughout, $x_{0} = 10\text{km}$ and $p_{1} = p_{2} = \dots = p_{N} = \frac{1}{2}$. Colours show the strategy, as in the legend, and line segments join neighbouring points.}
    \label{fig:NVMemory}
\end{figure*}

\begin{figure*}
    \centering
    \includegraphics[width=0.95\textwidth]{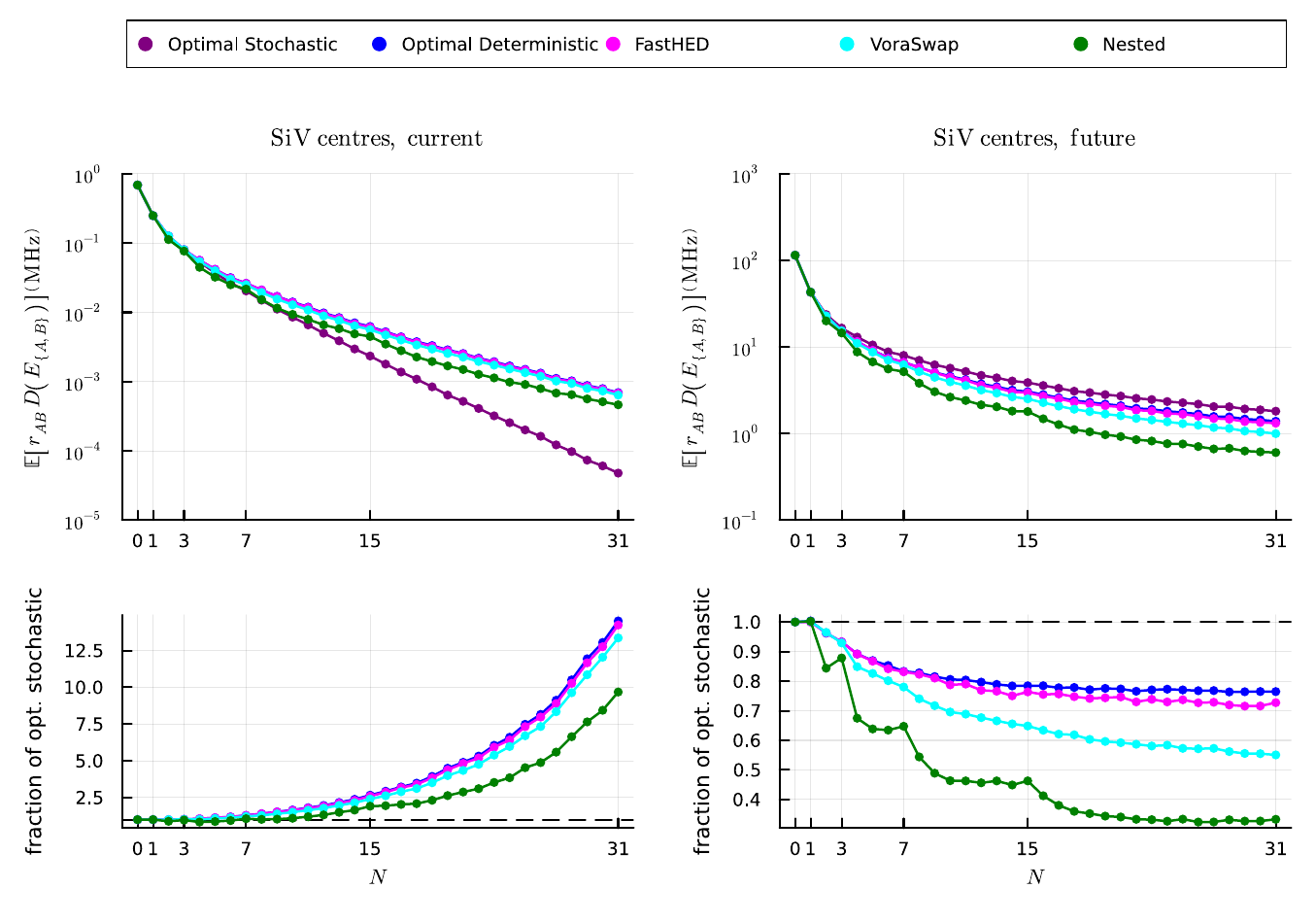}
    \caption{Figure~\ref{fig:NVMemory}, but for SiV centres, rather than NV centres.}
    \label{fig:SiVMemory}
\end{figure*}

\begin{figure*}
    \centering
    \includegraphics[width=0.95\textwidth]{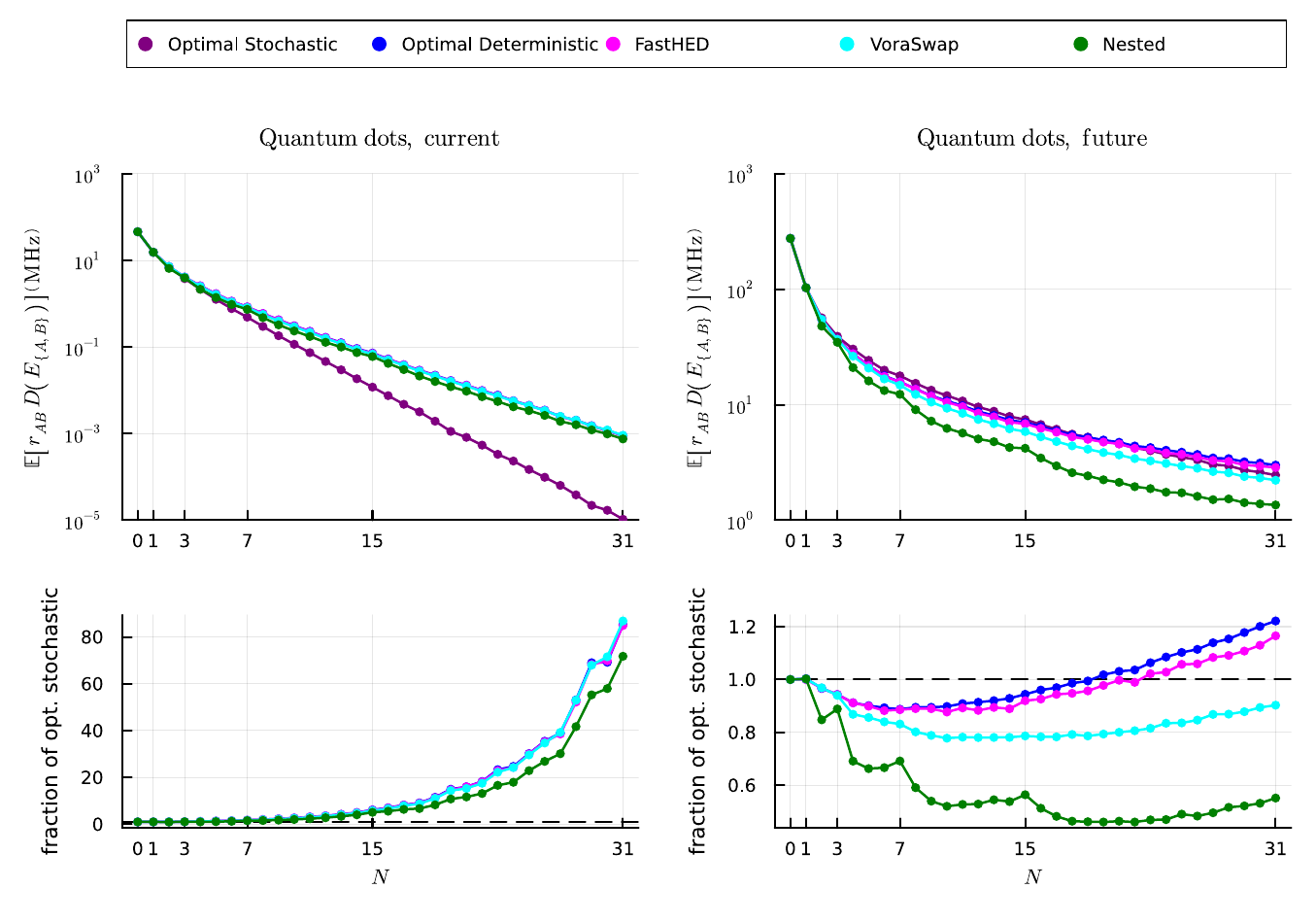}
    \caption{Figure~\ref{fig:NVMemory}, but for quantum dots, rather than NV centres.}
    \label{fig:QDMemory}
\end{figure*}

\begin{figure*}
    \centering
    \includegraphics[width=0.95\textwidth]{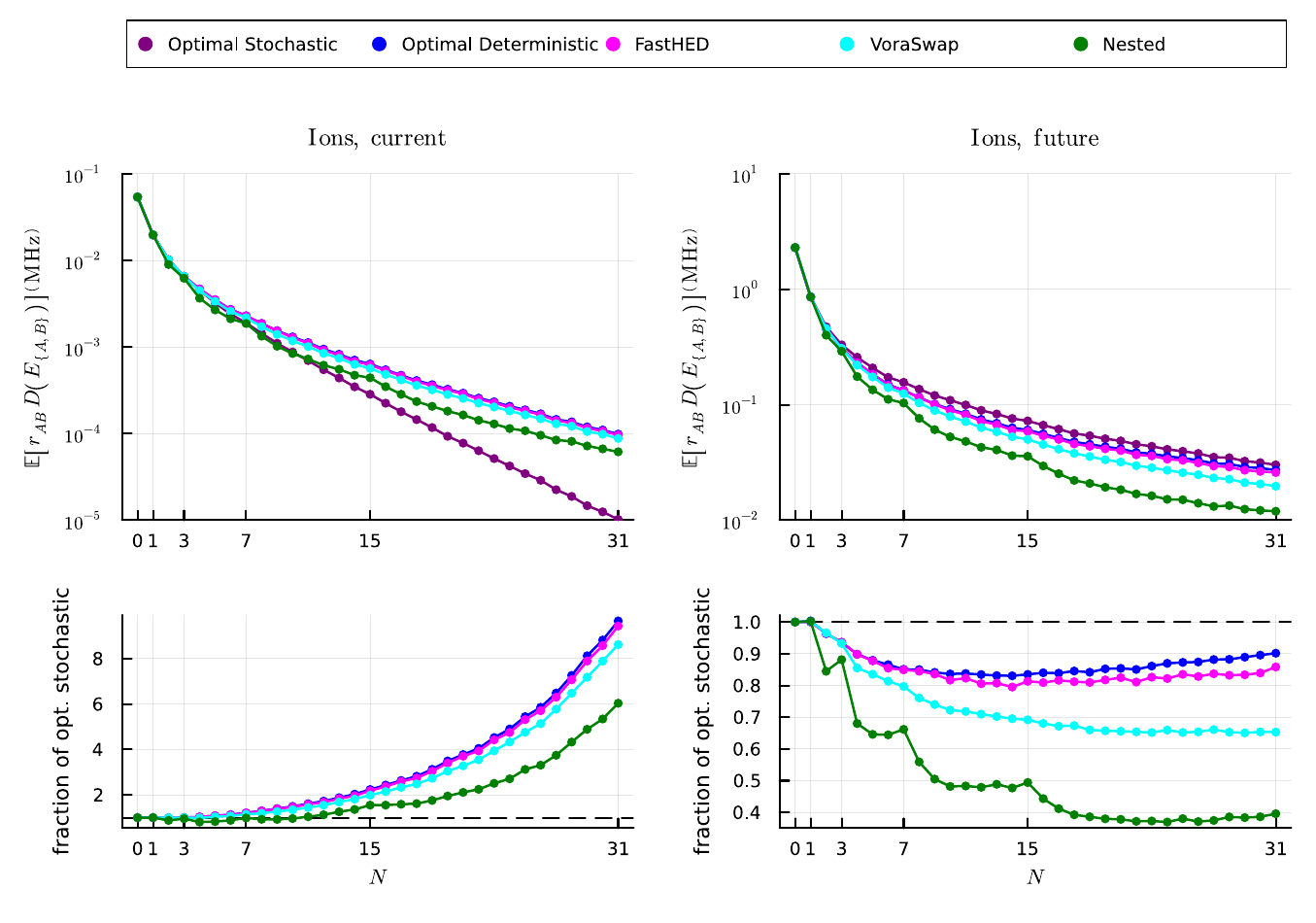}
    \caption{Figure~\ref{fig:NVMemory}, but for ions, rather than NV centres.}
    \label{fig:IMemory}
\end{figure*}

\begin{figure*}
    \centering
    \includegraphics[width=0.95\textwidth]{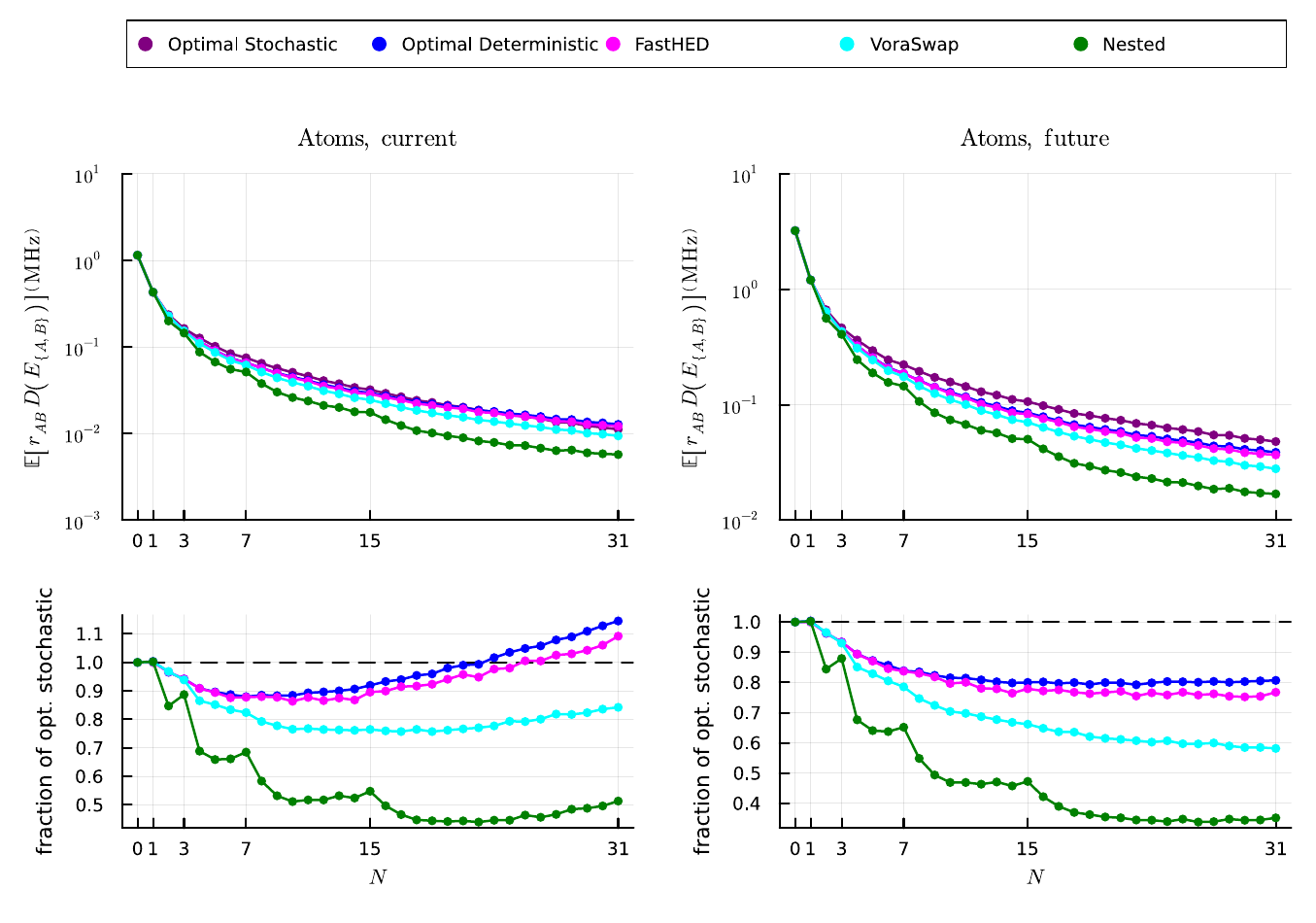}
    \caption{Figure~\ref{fig:NVMemory}, but for atoms, rather than NV centres.}
    \label{fig:AMemory}
\end{figure*}

Figure~\ref{fig:absoluteRate} shows the absolute end-to-end rates behind Figure~\ref{fig:relativeRate}.
Figure~\ref{fig:RelativeRatesGrid} extends Figure~\ref{fig:relativeRate} to other swap success probabilities and link-length scales.
Figures~\ref{fig:NVMemory} to~\ref{fig:AMemory} show, for each memory platform of Table~\ref{tab:Memories}, the distillable-entanglement rates behind Figure~\ref{fig:Hook}.

\vspace{-1.5cm}

\clearpage
\onecolumngrid
\section{Algorithms}\label{app:algos}








\vspace{-0.1cm}
\begin{algorithm*}[h]
\caption{Generate tree notation for successive swapping strategies.}\label{alg:TreeNotation}
\begin{algorithmic}[1]
\Function{FindChildren}{$X, Y$}
    \Statex \textbf{Input:} Endpoints $X, Y \in V$ with $X < Y$
    \Statex \textbf{Side Effect:} Populates global child-set mapping $C[n]$ for each repeater $R_n$
    
    \If{there are no repeaters strictly between $X$ and $Y$}
        \State \Return $\emptyset$ \Comment{Base case: neighbouring nodes, no swap required}
    \EndIf
    
    \State $n \gets k_{XY}$ \Comment{Identify the repeater responsible for swapping between $X$ and $Y$}
    
    \State $L \gets \Call{FindChildren}{X, R_n}$ \Comment{Recursively analyse left segment}
    \If{$L \neq \emptyset$}
        \State $C[n] \gets C[n] \cup \{L\}$ \Comment{Add left child repeater label}
    \EndIf
    
    \State $R \gets \Call{FindChildren}{R_n, Y}$ \Comment{Recursively analyse right segment}
    \If{$R \neq \emptyset$}
        \State $C[n] \gets C[n] \cup \{R\}$ \Comment{Add right child repeater label}
    \EndIf
    
    \State \Return $n$ \Comment{Return this node's label to its parent}
\EndFunction

\Statex
\Procedure{GenerateTreeNotation}{$N$}
    \Statex \textbf{Input:} Number of repeaters $N \in \mathbb{N}$
    \Statex \textbf{Output:} $N$-element list $(C[1], C[2], \dots, C[N])$ of child sets
    
    \For{$i \gets 1 \text{ to } N$}
        \State $C[i] \gets \emptyset$ \Comment{Initialize all child sets as empty}
    \EndFor
    
    \State \Call{FindChildren}{$A, B$} \Comment{Populate $C$ starting from root segment $(A, B)$}
    
    \State \Return $(C[1], C[2], \dots, C[N])$
\EndProcedure
\end{algorithmic}
\end{algorithm*}

\begin{algorithm*}
\caption{Compute nested swapping rate and tree.}\label{alg:NestedRate}
\begin{algorithmic}[1]
\Function{NestedCalc}{$X, Y, (p_1, p_2, \dots, p_N), (r_{AR_1}, r_{R_1R_2}, \dots, r_{R_NB})$}
    \Statex \textbf{Input:} Endpoints $X, Y \in V$ with $X < Y$, swap success probabilities $p_n$ for $R_n$, link rates $r_{X'Y'}$ for neighbouring $X', Y' \in V$
    \Statex \textbf{Output:} Pair $(\text{rate}, \text{label})$ where $\text{rate}$ is the segment rate and $\text{label}$ is the root repeater label (or $\emptyset$)
    \Statex \textbf{Side Effect:} Populates the global child-set mapping $C[n]$ for intermediate repeaters
    
    \If{there are no repeaters strictly between $X$ and $Y$} \Comment{Base case: neighbouring nodes ($m(Y) = m(X) + 1$)}
        \State \Return $(r_{XY}, \emptyset)$
    \EndIf
    
    \State $\text{mid} \gets \left\lfloor \frac{m(X) + m(Y)}{2} \right\rfloor$ \Comment{Select balanced midpoint repeater $R_{\text{mid}}$}
    
    \State $(r_L, L) \gets \Call{NestedCalc}{X, R_{\text{mid}}, (p_1, \dots, p_N), (r_{AR_1}, \dots, r_{R_NB})}$ \Comment{Recursively process left segment}
    \State $(r_R, R) \gets \Call{NestedCalc}{R_{\text{mid}}, Y, (p_1, \dots, p_N), (r_{AR_1}, \dots, r_{R_NB})}$ \Comment{Recursively process right segment}
    
    \State $\text{rate} \gets p_{\text{mid}} \cdot \min(\{r_L, r_R\})$
    
    \If{$L \neq \emptyset$}
        \State $C[\text{mid}] \gets C[\text{mid}] \cup \{L\}$ \Comment{Add left child repeater label}
    \EndIf
    
    \If{$R \neq \emptyset$}
        \State $C[\text{mid}] \gets C[\text{mid}] \cup \{R\}$ \Comment{Add right child repeater label}
    \EndIf
    
    \State \Return $(\text{rate}, \text{mid})$
\EndFunction

\Statex
\Procedure{ComputeNestedRate}{$N, (p_1, p_2, \dots, p_N), (r_{AR_1}, r_{R_1R_2}, \dots, r_{R_NB})$}
    \Statex \textbf{Input:} Number of repeaters $N$, swap success probabilities $p_n$ for $R_n$, link rates $r_{X'Y'}$ for neighbouring $X', Y' \in V$
    \Statex \textbf{Output:} Pair $(r_{AB}, (C[1], C[2], \dots, C[N]))$ containing total rate and tree structure
    
    \If{$N = 0$}
        \State \Return $(r_{AB}, ())$ \Comment{Trivial case: direct link between $A$ and $B$}
    \EndIf
    
    \For{$k \gets 1 \text{ to } N$}
        \State $C[k] \gets \emptyset$ \Comment{Initialize child sets for all repeaters}
    \EndFor
    
    \State $(r_{AB}, \text{root}) \gets \Call{NestedCalc}{A, B, (p_1, \dots, p_N), (r_{AR_1}, \dots, r_{R_NB})}$ \Comment{Evaluate full path from $A$ to $B$}
    
    \State \Return $(r_{AB}, (C[1], C[2], \dots, C[N]))$
\EndProcedure
\end{algorithmic}
\end{algorithm*}


\begin{algorithm*}
\caption{Greedy VoraSwap subroutine.}\label{alg:GreedySubroutine}
\begin{algorithmic}[1]
\Function{GreedySwapRate}{$N, (p_1, \dots, p_N), (r_{AR_1}, \dots, r_{R_NB})$}
    \Statex \textbf{Input:} Number of repeaters $N$, swap success probabilities $p_n$ for $R_n$, link rates $r_{X'Y'}$ for neighbouring $X', Y' \in V$
    \Statex \textbf{Output:} Pair $(r_{AB}, (C_{\text{greedy}}[1], \dots, C_{\text{greedy}}[N]))$
    
    \For{$k \gets 1 \text{ to } N$} $C_{\text{greedy}}[k] \gets \emptyset$ \EndFor \Comment{Initialize child sets for all repeaters}
    
    \For{$i \gets 1 \text{ to } N+1$}
        \State $\text{alive}[i] \gets \text{true}$, $\text{version}[i] \gets 0$, $\text{tree\_root}[i] \gets \emptyset$
        \State $\text{left\_edge}[i] \gets i - 1$, $\text{right\_edge}[i] \gets i$
        \State $r_{m^{-1}(i-1) m^{-1}(i)} \gets \text{rate of } i\text{-th chain link}$
    \EndFor
    
    \For{$i \gets 1 \text{ to } N$} $\text{nxt}[i] \gets i + 1$, $\text{prv}[i + 1] \gets i$ \EndFor
    \State $\text{prv}[1] \gets 0$, $\text{nxt}[N+1] \gets 0$ \Comment{Mark the two ends of the chain}

    \State Initialize priority queue (max-heap) $H$
    \For{$i \gets 1 \text{ to } N$}
        \State $r_1 \gets r_{m^{-1}(\text{left\_edge}[i]) m^{-1}(\text{right\_edge}[i])}$, $r_2 \gets r_{m^{-1}(\text{left\_edge}[i+1]) m^{-1}(\text{right\_edge}[i+1])}$
        \State Insert $(p_i \cdot \min(\{r_1, r_2\}), i, i+1, \text{version}[i], \text{version}[i+1])$ into $H$
    \EndFor

    \State $\text{remaining} \gets N+1$
    \While{$\text{remaining} > 1$}
        \State Extract tuple $(\text{val}, i, j, v_i, v_j)$ with maximum $\text{val}$ from $H$
        \If{$\text{not } (\text{alive}[i] \text{ and } \text{alive}[j] \text{ and } \text{nxt}[i] = j \text{ and } \text{version}[i] = v_i \text{ and } \text{version}[j] = v_j)$}
            \State \textbf{continue} \Comment{Skip out-of-date entry}
        \EndIf

        \State $k \gets \text{right\_edge}[i]$ \Comment{Index of the repeater at which the swap takes place}
        \State $r_i \gets r_{m^{-1}(\text{left\_edge}[i]) m^{-1}(\text{right\_edge}[i])}$, $r_j \gets r_{m^{-1}(\text{left\_edge}[j]) m^{-1}(\text{right\_edge}[j])}$
        \State $\text{cand\_rate} \gets p_k \cdot \min(\{r_i, r_j\})$
        
        \If{$\text{tree\_root}[i] \neq \emptyset$} $C_{\text{greedy}}[k] \gets C_{\text{greedy}}[k] \cup \{\text{tree\_root}[i]\}$ \EndIf
        \If{$\text{tree\_root}[j] \neq \emptyset$} $C_{\text{greedy}}[k] \gets C_{\text{greedy}}[k] \cup \{\text{tree\_root}[j]\}$ \EndIf

        \State $\text{right\_edge}[i] \gets \text{right\_edge}[j]$
        \State $r_{m^{-1}(\text{left\_edge}[i]) m^{-1}(\text{right\_edge}[i])} \gets \text{cand\_rate}$
        \State $\text{tree\_root}[i] \gets k$, $\text{version}[i] \gets \text{version}[i] + 1$, $\text{alive}[j] \gets \text{false}$, $\text{remaining} \gets \text{remaining} - 1$

        \State $\text{nxt}[i] \gets \text{nxt}[j]$
        \If{$\text{nxt}[j] \neq 0$} $\text{prv}[\text{nxt}[j]] \gets i$ \EndIf

        \If{$\text{prv}[i] \neq 0$}
            \State $\text{prev\_idx} \gets \text{prv}[i]$, $k_L \gets \text{right\_edge}[\text{prev\_idx}]$
            \State $r_L \gets r_{m^{-1}(\text{left\_edge}[\text{prev\_idx}]) m^{-1}(\text{right\_edge}[\text{prev\_idx}])}$, $r_{\text{curr}} \gets r_{m^{-1}(\text{left\_edge}[i]) m^{-1}(\text{right\_edge}[i])}$
            \State Insert $(p_{k_L} \cdot \min(\{r_L, r_{\text{curr}}\}), \text{prev\_idx}, i, \text{version}[\text{prev\_idx}], \text{version}[i])$ into $H$
        \EndIf
        
        \If{$\text{nxt}[i] \neq 0$}
            \State $\text{next\_idx} \gets \text{nxt}[i]$, $k_R \gets \text{right\_edge}[i]$
            \State $r_{\text{curr}} \gets r_{m^{-1}(\text{left\_edge}[i]) m^{-1}(\text{right\_edge}[i])}$, $r_R \gets r_{m^{-1}(\text{left\_edge}[\text{next\_idx}]) m^{-1}(\text{right\_edge}[\text{next\_idx}])}$
            \State Insert $(p_{k_R} \cdot \min(\{r_{\text{curr}}, r_R\}), i, \text{next\_idx}, \text{version}[i], \text{version}[\text{next\_idx}])$ into $H$
        \EndIf
    \EndWhile

    \State \Return $(r_{AB}, (C_{\text{greedy}}[1], C_{\text{greedy}}[2], \dots, C_{\text{greedy}}[N]))$
\EndFunction
\end{algorithmic}
\end{algorithm*}

\begin{algorithm*}
\caption{Compute VoraSwap rate and tree, using Algorithms \ref{alg:NestedRate} and \ref{alg:GreedySubroutine}.}\label{alg:VoraSwapRate}
\begin{algorithmic}[1]
\Procedure{ComputeVoraSwapRate}{$N, (p_1, p_2, \dots, p_N), (r_{AR_1}, r_{R_1R_2}, \dots, r_{R_NB})$}
    \Statex \textbf{Input:} Number of repeaters $N$, swap success probabilities $p_n$ for $R_n$, link rates $r_{X'Y'}$ for neighbouring $X', Y' \in V$
    \Statex \textbf{Output:} Pair $(r_{AB}, (C[1], C[2], \dots, C[N]))$ containing maximum total rate and corresponding tree structure
    
    \If{$N = 0$}
        \State \Return $(r_{AB}, ())$ \Comment{Trivial case: direct link between $A$ and $B$}
    \EndIf

    \State $(r_{\text{greedy}}, T_{\text{greedy}}) \gets \Call{GreedySwapRate}{N, (p_1, \dots, p_N), (r_{AR_1}, \dots, r_{R_NB})}$
    \State $(r_{\text{nested}}, T_{\text{nested}}) \gets \Call{ComputeNestedRate}{N, (p_1, \dots, p_N), (r_{AR_1}, \dots, r_{R_NB})}$

    \If{$r_{\text{nested}} > r_{\text{greedy}}$}
        \State \Return $(r_{\text{nested}}, T_{\text{nested}})$
    \Else
        \State \Return $(r_{\text{greedy}}, T_{\text{greedy}})$
    \EndIf
\EndProcedure
\end{algorithmic}
\end{algorithm*}

\begin{algorithm*}
\caption{Compute optimal deterministic swapping tree and its end-to-end entanglement distribution rate.}\label{alg:OptimalSwapping}
\begin{algorithmic}[1]
\Procedure{ComputeOptimalStrategy}{$N, (p_1, \dots, p_N), (r_{AR_1}, r_{R_1R_2}, \dots, r_{R_NB})$}
    \Statex \textbf{Input:} Number of repeaters $N \in \mathbb{N}$, swap success probabilities $p_n$ for $R_n$, link rates $r_{XY}$ for neighbouring $X, Y \in V$
    \Statex \textbf{Output:} Optimal rates $r_{XY}$ and repeater indices $k_{XY}$ for all $X, Y \in V$ with $X < Y$
    
    \Statex \Comment{\textbf{Base case:} $0$ intermediate nodes between $X$ and $Y$}
    \State Rates $r_{XY}$ are given for all neighbouring pairs $(X, Y) \in V^2$
    
    \Statex \Comment{\textbf{Inductive step:} $j$ intermediate nodes between $X$ and $Y$, for $j = 1 \text{ to } N$}
    \For{$j \gets 1 \text{ to } N$}
        \For{all $(X, Y) \in V^2$ such that $X < Y$ with exactly $j$ intermediate nodes}
            \State $r_{XY} \gets -\infty$
            
            \For{all $n \in \{n \in \mathbb{N} \mid X < R_n < Y\}$ in ascending order}
                \State $\text{candidate} \gets p_n \cdot \min(\{r_{XR_n}, r_{R_nY}\})$
                
                \If{$\text{candidate} > r_{XY}$} \Comment{Strict inequality keeps the lowest $n$ in a tie}
                    \State $r_{XY} \gets \text{candidate}$
                    \State $k_{XY} \gets n$
                \EndIf
            \EndFor
        \EndFor
    \EndFor
    
    \State \Return $\{r_{XY}\}, \{k_{XY}\}$ for all $X < Y$
\EndProcedure
\end{algorithmic}
\end{algorithm*}

\begin{algorithm*}
\caption{Reconstruct tree from dynamic programming choices.}\label{alg:ReconstructDP}
\begin{algorithmic}[1]
\Function{BuildChildrenList}{$X, Y, \{k_{U V}\}$}
    \Statex \textbf{Input:} Segment endpoints $X, Y \in V$ with $X < Y$, optimal split mapping $k_{UV}$
    \Statex \textbf{Output:} Root repeater label for subsegment (or $\emptyset$)
    \Statex \textbf{Side Effect:} Populates global child-set mapping $C[n]$ for intermediate repeaters
    
    \If{$m(Y) = m(X) + 1$}
        \State \Return $\emptyset$ \Comment{Base case: neighbouring nodes, no intermediate swap repeater}
    \EndIf
    
    \State $n \gets k_{XY}$ \Comment{Retrieve optimal cut repeater $R_n$ for segment $(X, Y)$}
    
    \State $L \gets \Call{BuildChildrenList}{X, R_n, \{k_{U V}\}}$ \Comment{Recursively reconstruct left subtree}
    \State $R \gets \Call{BuildChildrenList}{R_n, Y, \{k_{U V}\}}$ \Comment{Recursively reconstruct right subtree}
    
    \If{$L \neq \emptyset$}
        \State $C[n] \gets C[n] \cup \{L\}$ \Comment{Add left child repeater label}
    \EndIf
    
    \If{$R \neq \emptyset$}
        \State $C[n] \gets C[n] \cup \{R\}$ \Comment{Add right child repeater label}
    \EndIf
    
    \State \Return $n$ \Comment{Return root repeater index $n$ to parent caller}
\EndFunction
\end{algorithmic}
\end{algorithm*}

\begin{algorithm*}
\caption{FastOpt: an efficient implementation of Algorithm~\ref{alg:OptimalSwapping}. Algorithm~\ref{alg:ReconstructDP} is used to build the swapping tree.}\label{alg:ComputeOptimalDP}
\begin{algorithmic}[1]
\Procedure{ComputeOptimalStrategyFast}{$N,(p_1,\dots,p_N),(r_{AR_1},\dots,r_{R_NB})$}
  \State Store the link rates as $r_{a,a+1}$ for $a=0,\dots,N$
  \State Initialize empty double-ended queues $\mathrm{row}[0..N+1]$ and $\mathrm{col}[0..N+1]$
  \State $t[a]\gets a$ for $a=0,\dots,N+1$
    \Comment{Persistent crossover pointer; $t[a]=a$ means an empty initial segment}
  \For{$a\gets 0$ \textbf{to} $N$}
    \Comment{Start the queues with the single links}
    \If{$a+1\le N$} \Call{PushRow}{$\mathrm{row}[a],\,p_{a+1}r_{a,a+1},\,a+1$} \EndIf
    \If{$a\ge 1$} \Call{PushCol}{$\mathrm{col}[a+1],\,p_a r_{a,a+1},\,a$} \EndIf
  \EndFor
  \For{$\ell\gets 2$ \textbf{to} $N+1$}
    \Comment{Segment length, in links}
    \For{$a\gets 0$ \textbf{to} $N+1-\ell$}
      \State $b\gets a+\ell$
      \While{$t[a]+1\le b-1$ \textbf{and} $r_{a,\,t[a]+1}\ge r_{t[a]+1,\,b}$}
        \State $t[a]\gets t[a]+1$
          \Comment{Compare both halves at the same split}
      \EndWhile
      \State Remove front entries of $\mathrm{row}[a]$ with index $\le t[a]$
        \Comment{Row window: $t[a]<k<b$}
      \State Remove front entries of $\mathrm{col}[b]$ with index $>t[a]$
        \Comment{Column window: $a<k\le t[a]$}
      \State $(v_c,k_c)\gets$ front of $\mathrm{col}[b]$, or $(-\infty,\varnothing)$ if empty
      \State $(v_r,k_r)\gets$ front of $\mathrm{row}[a]$, or $(-\infty,\varnothing)$ if empty
      \If{$v_c\ge v_r$} \State $(r_{ab},k_{ab})\gets(v_c,k_c)$
        \Comment{Column indices are lower: prefer them in a tie}
      \Else \State $(r_{ab},k_{ab})\gets(v_r,k_r)$
      \EndIf
      \If{$b\le N$} \Call{PushRow}{$\mathrm{row}[a],\,p_b r_{ab},\,b$} \EndIf
      \If{$a\ge 1$} \Call{PushCol}{$\mathrm{col}[b],\,p_a r_{ab},\,a$} \EndIf
    \EndFor
  \EndFor
  \For{$n\gets 1$ \textbf{to} $N$} $C[n]\gets\emptyset$ \EndFor
  \State \Call{BuildChildrenList}{$A,B,\{k_{UV}\}$}
  \State \Return $(r_{0,N+1},(C[1],\dots,C[N]))$
\EndProcedure
\Statex
\Procedure{PushRow}{$Q,v,k$}
  \Comment{Indices arrive in increasing order}
  \While{$Q$ non-empty \textbf{and} back value of $Q<v$} remove the back of $Q$ \EndWhile
  \State Append $(v,k)$ to the back of $Q$
\EndProcedure
\Procedure{PushCol}{$Q,v,k$}
  \Comment{Indices arrive in decreasing order}
  \While{$Q$ non-empty \textbf{and} back value of $Q\le v$} remove the back of $Q$ \EndWhile
  \State Append $(v,k)$ to the back of $Q$
\EndProcedure
\end{algorithmic}
\end{algorithm*}

\begin{algorithm*}
\caption{Compute the FastHED swapping tree and its end-to-end entanglement distribution rate. Algorithm~\ref{alg:ReconstructDP} is used to build the swapping tree.}\label{alg:FastHED}
\begin{algorithmic}[1]
\Procedure{ComputeFastHEDStrategy}{$N, (p_1, \dots, p_N), (r_{AR_1}, r_{R_1R_2}, \dots, r_{R_NB}), w$}
    \Statex \textbf{Input:} Number of repeaters $N \in \mathbb{N}$, swap success probabilities $p_n$ for $R_n$, link rates $r_{XY}$ for neighbouring $X, Y \in V$, window width $w > 0$ (default $w = 1$)
    \Statex \textbf{Output:} Pair $(r_{AB}, (C[1], \dots, C[N]))$ containing the rate and tree of the strategy found

    \If{$N = 0$}
        \State \Return $(r_{AB}, ())$ \Comment{Trivial case: direct link between $A$ and $B$}
    \EndIf

    \Statex \Comment{\textbf{Pass 1 (top-down):} find the segments that can arise}
    \State $S[\ell] \gets \emptyset$ for $\ell = 2, \dots, N+1$
        \Comment{$S[\ell]$: left endpoints $X$ of needed segments $(X, Y)$ with $m(Y) - m(X) = \ell \geq 2$}
    \State $S[N+1] \gets \{A\}$
    \For{$\ell \gets N+1$ \textbf{down to} $2$}
        \For{all $X \in S[\ell]$}
            \State $Y \gets m^{-1}\left(m(X) + \ell\right)$
            \For{all $k \in$ \Call{Window}{$X, Y, w$}}
                \If{$k - m(X) \geq 2$} add $X$ to $S[k - m(X)]$ \EndIf
                    \Comment{Left sub-segment $(X, R_k)$}
                \If{$m(Y) - k \geq 2$} add $R_k$ to $S[m(Y) - k]$ \EndIf
                    \Comment{Right sub-segment $(R_k, Y)$}
            \EndFor
        \EndFor
    \EndFor

    \Statex \Comment{\textbf{Pass 2 (bottom-up):} the dynamic programme, on needed segments and candidate splits only}
    \For{$\ell \gets 2$ \textbf{to} $N+1$}
        \For{all $X \in S[\ell]$}
            \State $Y \gets m^{-1}\left(m(X) + \ell\right)$; $r_{XY} \gets -\infty$
            \For{all $k \in$ \Call{Window}{$X, Y, w$} in ascending order}
                \State $\text{candidate} \gets p_k \cdot \min(\{r_{XR_k}, r_{R_kY}\})$
                \If{$\text{candidate} > r_{XY}$} \Comment{Strict inequality keeps the lowest $k$ in a tie}
                    \State $r_{XY} \gets \text{candidate}$; $k_{XY} \gets k$
                \EndIf
            \EndFor
        \EndFor
    \EndFor

    \For{$n \gets 1$ \textbf{to} $N$} $C[n] \gets \emptyset$ \EndFor
    \State \Call{BuildChildrenList}{$A, B, \{k_{UV}\}$}
    \State \Return $(r_{AB}, (C[1], \dots, C[N]))$
\EndProcedure
\Statex
\Function{Window}{$X, Y, w$}
    \Statex \textbf{Output:} The candidate indices $k$ for the split of segment $(X, Y)$: those within $\lfloor w\log_{2}(m(Y) - m(X))\rfloor$ of its centre
    \State $K \gets \left\lfloor w\log_{2}\left(m(Y) - m(X)\right) \right\rfloor$
    \State $k_{\min} \gets \max\left(m(X) + 1, \left\lceil \frac{m(X) + m(Y) - 2K}{2} \right\rceil\right)$
    \State $k_{\max} \gets \min\left(m(Y) - 1, \left\lfloor \frac{m(X) + m(Y) + 2K}{2} \right\rfloor\right)$
    \State \Return $\{k_{\min}, k_{\min} + 1, \dots, k_{\max}\}$
\EndFunction
\end{algorithmic}
\end{algorithm*}

\ForwardAgeAlgorithm

\clearpage

\bibliography{references}

\end{document}